\documentclass[aps,prd,twocolumn,superscriptaddress,nofootinbib,10pt]{revtex4-2}

\usepackage{amsmath,amssymb,mathrsfs,bm}
\usepackage{graphicx}
\usepackage{xcolor}
\usepackage{amsthm}
\usepackage[hidelinks]{hyperref}
\usepackage{orcidlink}

\definecolor{lime}{HTML}{A6CE39}

\DeclareRobustCommand{\orcidicon}{%
\begin{tikzpicture}
\draw[lime,fill=lime]
(0,0) circle (0.16)
node[white]{{\sffamily\tiny ID}};
\draw[white,fill=white]
(-0.0625,0.095) circle (0.007);
\end{tikzpicture}
\hspace{-1.5mm}
}

\newcommand{\orcidAndrew}{\href{https://orcid.org/0009-0000-5736-5949}{\orcidicon}}
\newcommand{\orcidHenrique}{\href{https://orcid.org/0000-0001-7565-4277}{\orcidicon}}
\newcommand{\orcidFrancisco}{\href{https://orcid.org/0000-0002-9388-8373}{\orcidicon}}
\newcommand{\orcidManuel}{\href{https://orcid.org/0000-0001-8586-0285}{\orcidicon}}

\begin{document}

\title{Thin-shell black bounces with dyonic Maxwell fields in anti-de Sitter spacetime}

\author{Francisco S. N. Lobo\,\orcidFrancisco}
\email{fslobo@ciencias.ulisboa.pt}
\affiliation{
Instituto de Astrofísica e Ciências do Espaço, Faculdade de Ciências, Universidade de Lisboa, 1749-016 Lisbon, Portugal
}
\affiliation{
Departamento de Física, Faculdade de Ciências, Universidade de Lisboa, 1749-016 Lisbon, Portugal
}

\author{Manuel E. Rodrigues\,\orcidManuel}
\email{esialg@gmail.com}
\affiliation{
Faculdade de Física, Programa de Pós-Graduação em Física, Universidade Federal do Pará, 66075-110 Belém, Pará, Brazil
}

\affiliation{
Faculdade de Ciências Exatas e Tecnologia, Universidade Federal do Pará, Campus Universitário de Abaetetuba, 68440-000 Abaetetuba, Pará, Brazil
}

\author{Marcos V. de S. Silva}
\email{marcos.vinicius@icen.ufpa.br}
\affiliation{Faculdade de F\'{\i}sica, Universidade Federal do Par\'{a}, Campus Universit\'{a}rio de Salin\'{o}polis, 68721-000, Salin\'opolis, Par\'{a}, Brazil}

\author{Andrew S. de Siqueira\,\orcidAndrew}
\email{ansiquei@yahoo.com.br}
\affiliation{
Faculdade de Física, Programa de Pós-Graduação em Física, Universidade Federal do Pará, 66075-110 Belém, Pará, Brazil
}

\author{Henrique A. Vieira\,\orcidHenrique}
\email{henriquefisica2017@gmail.com}
\affiliation{
Faculdade de Física, Programa de Pós-Graduação em Física, Universidade Federal do Pará, 66075-110 Belém, Pará, Brazil
}


\begin{abstract}
In spherical Einstein gravity coupled to linear (Maxwell) electrodynamics, the areal radius is affine-linear along radial null geodesics. This invariant obstruction excludes a smooth reversal from decreasing to increasing area. We construct a distributional black bounce by joining two dyonic Reissner--Nordstr\"om--anti-de Sitter regions at a timelike shell below the inner horizon. The electric and magnetic fluxes match across the junction without surface electromagnetic sources. The negative surface energy of the layer produces a positive jump $4|E|/a_0$ in the radial null expansion, where $E$ is the Killing constant of the ray and $a_0$ is the shell radius. For a linear barotropic surface fluid, subextremal examples admit a restoring spherical mode at linear order. The width of the stable pressure--density slope interval vanishes as $Ma_0/(4Q^2)$ when $a_0\to0$ at fixed $M$ and $Q\ne0$. Transverse geodesics cross with continuous tangent, and local grazing trajectories can either reflect or cross. The horizon charts give local continuations in the exact background, with global completeness conditional on the full extension. We formulate local matching conditions for several candidate interfaces. The outer photon-sphere critical curve retains its Reissner--Nordstr\"om--anti-de Sitter form because the exterior metric is unchanged.
\end{abstract}

\maketitle


\section{Introduction}
The Reissner--Nordstr\"om (RN) solution provides a direct test of what an ordinary Maxwell field can support in a black hole interior. The inner horizon separates the nonstatic region from an inner static region, where the charged solution terminates at a timelike curvature singularity. Replacing the singularity by a positive minimum of the areal radius would let infalling trajectories continue through a region where the area of the symmetry spheres increases again. The existence of such a continuation depends on two ingredients: the local equation for the areal radius and the global identification of the regions it connects. The Schwarzschild, RN, Kerr, and Kerr--Newman solutions illustrate the importance of that distinction in general relativity \cite{Schwarzschild1916,Reissner1916,Nordstrom1918,Kerr1963,Newman1965}. Gravitational-wave observations and horizon-scale imaging have sharpened tests of compact-object exteriors \cite{Abbott2016,EHT2019,EHT2022}.

Regular black hole and black bounce models address the interior by changing its geometry and, where needed, its matter source \cite{Bardeen1968,Dymnikova1992,AyonBeatoGarcia1999,AyonBeatoGarcia2000,Bronnikov2001,Hayward2006,RodriguesSilva2018,SimpsonVisser2019,LoboEtAl2021}. Smooth charged black bounce metrics make this problem especially concrete \cite{FranzinEtAl2021}. Their Reissner--Nordstr\"om-like lapse does not by itself determine the radial geometry or the stress that supports a minimum of the areal radius. Other constructions retain a linear electromagnetic constitutive law by introducing extra fields or couplings \cite{BBScalarLED2}. Here we keep linear Maxwell electrodynamics and the cosmological constant in the bulk. This choice isolates the stress that must be supplied at the junction and lets us test whether the electromagnetic flux itself requires a localized source. In spherical symmetry, the Maxwell stress has zero contraction with a radial null vector. The radial null focusing equation then fixes the affine rate at which the areal radius changes. A strict smooth minimum along a radial null ray is thereby excluded in electrovacuum. Equivalently, on each branch where the areal radius $w=\Sigma(r)$ is a valid coordinate, the bulk geometry is locally dyonic Reissner--Nordstr\"om--(anti-)de Sitter [RN--(A)dS]. Different choices of the radial label $r$ can describe the same bulk geometry. A stationary point of $\Sigma(r)$ calls for an independent check of whether a proposed continuation defines a nondegenerate metric.

The thin-shell formalism of Israel and the radial stability criterion of Poisson and Visser give a way to construct and test such a continuation \cite{Israel1966,PoissonVisser1995}. Eiroa and Romero analyzed charged exterior junctions~\cite{EiroaRomero2004}, and Dias and Lemos derived a general charged-shell stability criterion with a cosmological constant for exterior junctions~\cite{DiasLemos2010}. Thin shells constructed from black bounce backgrounds provide a related application \cite{Lobo2021}. In a closely related asymptotically flat construction, Mazharimousavi joined RN regions below the inner horizon and analyzed radial stability \cite{Mazharimousavi2025}. Here we treat the inner junction in dyonic RN--AdS and determine the electric and magnetic flux assignments that make the shell electromagnetically source-free. The invariant focusing equation identifies the obstruction in smooth electrovacuum and gives an exact relation between the Israel surface stress and the reversal of the radial null expansion. We also derive the small-radius scaling of the linear stability interval and resolve the local continuation of geodesics that graze the shell. The dyonic split enters the electromagnetic matching, while the bulk lapse and the shell dynamics depend on the total charge magnitude. The AdS setting also makes the distinction between junction dynamics and global evolution explicit, because an evolution problem for bulk waves requires boundary conditions at timelike infinity.

Our principal single-throat example joins two identical RN--AdS regions at a timelike shell of areal radius $a_0$, with $0<a_0<w_-<w_+$, where $w_-$ and $w_+$ are the inner and outer horizon radii. The shell has negative surface energy density, which supplies the defocusing needed for radial light rays to pass through a minimum of $w$. The surface fluid is described by a pressure--density slope $\beta_t^2$, defined at equilibrium. The shell stability calculation concerns a spherical radial displacement in the exact background. Perturbations of the Cauchy horizon pose a distinct problem. Mass inflation shows the importance of blueshift in a dynamical interior \cite{PoissonIsrael1990}. On the fixed RN--AdS background, linear scalar waves can extend continuously across the Cauchy horizon even when their local energy diverges \cite{Kehle2020,Kehle2021}. These results motivate a distinction between local shell stability and the regularity of the horizon through which trajectories reach it. The same local junction conditions apply at each of a finite collection of disjoint timelike interfaces. A connected configuration requires compatible retained patches and global identifications. We also examine profiles with several extrema, as in other black bounce models \cite{RodriguesSilva2023,RodriguesSilva2025}. In the present electrovacuum setting, each extremum supplies a candidate junction whose physical interpretation depends on the retained branches and the matching conditions.

Section~\ref{sec:action_field_equations} presents the field equations and their distributional form. Section~\ref{sec:general_solution_A} derives the bulk geometry, the shell matching and stability equations, and the surface-energy conditions. Section~\ref{sec:sigma_models} examines the areal-radius profiles and evaluates the local junction criteria at selected extrema. Section~\ref{sec:geodesic_completeness} treats geodesic continuation, grazing trajectories, and the horizon charts underlying the conformal block diagram. Section~\ref{sec:shadows} analyzes photon-sphere critical curves.

\section{Action, Field Equations and Linear Electrodynamics}
\label{sec:action_field_equations}
We use units with $c=1$ and signature $(+---)$. Greek indices run over spacetime, $R$ is the Ricci scalar, $g=\det(g_{\mu\nu})$, and $\Lambda$ is the cosmological constant. The local electromagnetic potential is $A_\mu$. In each smooth bulk region, the action for Einstein gravity and an ordinary Maxwell field is
\begin{equation}
S=\int d^4x\sqrt{-g}\left[R+2\Lambda+4\mathcal{F}\right], \label{eq:action_led}
\end{equation}
where
\begin{equation}
\mathcal{F}=\frac{1}{4}F_{\mu\nu}F^{\mu\nu}, \qquad F_{\mu\nu}=\partial_\mu A_\nu-\partial_\nu A_\mu .
\end{equation}
The bulk action in Eq.~\eqref{eq:action_led} uses a unit coefficient for the Ricci scalar. To restore the conventional overall normalization, multiply the whole action by $-1/(2\kappa^2)$, where $\kappa^2=8\pi G$ and $G$ is Newton's constant. This leaves the bulk field equations unchanged. The coefficient $4\mathcal F$ fixes the Maxwell normalization used below. The geometrized mass and charge parameters introduced below have dimensions of length, and $\Lambda$ has dimensions of inverse length squared.

The Riemann tensor is defined by
\begin{equation}
R^\rho{}_{\sigma\mu\nu} =\partial_\mu\Gamma^\rho_{\nu\sigma} -\partial_\nu\Gamma^\rho_{\mu\sigma}+\Gamma^\rho_{\mu\lambda}\Gamma^\lambda_{\nu\sigma} -\Gamma^\rho_{\nu\lambda}\Gamma^\lambda_{\mu\sigma},
\end{equation}
where $\Gamma^\rho_{\mu\nu}$ are the Levi-Civita connection coefficients and $R_{\sigma\nu}=R^\rho{}_{\sigma\rho\nu}$.

The variation with respect to the metric gives the mixed equations
\begin{equation}
\mathcal{E}^{\mu}_{\;\;\nu}=G^\mu_{\ \nu}-\Lambda\delta^\mu_{\ \nu}-\kappa^2T^\mu_{\ \nu}=0. \label{eq:mixed_einstein}
\end{equation}
Here $G^\mu{}_\nu$ is the mixed Einstein tensor and $\delta^\mu{}_\nu$ is the Kronecker delta. Variation with respect to the electromagnetic potential gives the vacuum Maxwell equation
\begin{equation}
\nabla_\mu F^{\mu\nu}=0, \label{eq:maxwell_eq}
\end{equation}
together with the Bianchi identity
\begin{equation}
\nabla_{[\alpha}F_{\mu\nu]}=0 .
\end{equation}

The electromagnetic energy-momentum tensor is defined as
\begin{equation}
T^\mu_{\ \nu}=\frac{2}{\kappa^2}\left(\delta^\mu_{\ \nu}\mathcal{F}+F^{\mu\alpha}F_{\alpha\nu}\right). \label{eq:T_mixed_definition}
\end{equation}

\subsection{Metric ansatz}
We start with the diagonal line element in a static, spherically symmetric chart
\begin{equation}
ds^2=A(r)dt^2-B(r)dr^2-\Sigma(r)^2\left(d\theta^2+\sin^2\theta d\phi^2\right). \label{eq:metricg}
\end{equation}
The functions $A(r)$ and $B(r)$ determine the temporal and radial metric coefficients. The areal-radius function $\Sigma(r)$ gives the area $4\pi\Sigma(r)^2$ of a sphere at fixed $t$ and $r$. The coordinates $t,r,\theta,\phi$ denote static-chart time, the radial label, and the spherical angles. Primes on functions of $r$ denote $d/dr$. The nonzero mixed Einstein tensor components are
\begin{align}
G^0_{\ 0}&= \frac{B^2-2B\Sigma\Sigma''-B\Sigma'^2+ \Sigma B'\Sigma'}{B^2\Sigma^2}, \label{eq:G00_general} \\[3pt]
G^1_{\ 1}&= \frac{AB-A\Sigma'^2-\Sigma A'\Sigma'}{AB\Sigma^2}, \label{eq:G11_general} \\[3pt]
G^2_{\ 2}=G^3_{\ 3} &=-\frac{1}{4A^2B^2\Sigma} \Big[4A^2B\Sigma''-2A^2B'\Sigma' \nonumber\\
&\quad+2AB\Sigma A''+2AB A'\Sigma' \nonumber\\
&\quad-A\Sigma A'B'-B\Sigma A'^2\Big]. \label{eq:G22_general}
\end{align}

\subsection{Dyonic Maxwell field}
The electric component follows from the first integral of the source-free Maxwell equation, $\partial_r(\sqrt{-g}F^{rt})=0$, whereas spherical symmetry and the Bianchi identity fix $F_{\theta\phi}=q_m\sin\theta$. The independent constants $q_e$ and $q_m$ specify the electric and magnetic flux parameters of the branch. The geometry depends on them only through the total charge $Q$ defined in Eq.~\eqref{eq:Q_definition}, while the distributional Maxwell equations fix the allowed relative signs across an interface. The dyonic electromagnetic field has the form
{\footnotesize
\begin{equation}
F_{\mu\nu}=
\begin{pmatrix}
0 & \displaystyle \frac{q_e\sqrt{A(r)B(r)}}{\Sigma(r)^2} & 0 & 0 \\
\displaystyle -\frac{q_e\sqrt{A(r)B(r)}}{\Sigma(r)^2} & 0 & 0 & 0 \\
0&0&0&q_m\sin\theta\\
0&0&-q_m\sin\theta&0
\end{pmatrix}
. \label{eq:Fdd_matrix}
\end{equation}
}
Then, the electromagnetic invariant is
\begin{equation}
\mathcal{F}(r)=\frac{q_m^2-q_e^2}{2\Sigma(r)^4}. \label{eq:F_invariant_notebook}
\end{equation}
For simplicity, we define the total geometrized charge magnitude $Q$ by
\begin{equation}
Q^2=q_e^2+q_m^2. \label{eq:Q_definition}
\end{equation}
The nonzero mixed components of the Maxwell stress tensor are then
\begin{equation}
T^0_{\ 0}=T^1_{\ 1}=\frac{Q^2}{\kappa^2\Sigma(r)^4}, \qquad T^2_{\ 2}=T^3_{\ 3}=-\frac{Q^2}{\kappa^2\Sigma(r)^4}. \label{eq:T_mixed_LED}
\end{equation}

Using Eqs.~\eqref{eq:G00_general}--\eqref{eq:G22_general} and \eqref{eq:T_mixed_LED}, the nontrivial mixed equations of motion can be written as follows
\begin{align}
\mathcal{E}^0_{\ 0}&\equiv G^0_{\ 0}-\frac{Q^2}{\Sigma^4}-\Lambda=0, \label{eq:E00_general} \\[1mm]
\mathcal{E}^1_{\ 1}&\equiv G^1_{\ 1}-\frac{Q^2}{\Sigma^4}-\Lambda=0, \label{eq:E11_general} \\[1mm]
\mathcal{E}^2_{\ 2}&\equiv G^2_{\ 2}+\frac{Q^2}{\Sigma^4}-\Lambda=0, \qquad \mathcal{E}^3_{\ 3}=\mathcal{E}^2_{\ 2}. \label{eq:E22_general}
\end{align}

\subsection{Distributional field equations}
\label{sec:distribution}
Let the timelike hypersurface $\mathcal H$ separate $\mathcal M_-$ and $\mathcal M_+$. In a common Gaussian normal chart, $\ell$ is signed proper distance, increasing from $\mathcal M_-$ to $\mathcal M_+$, and $y^a$ are coordinates intrinsic to the shell. Write
\begin{equation}
\begin{gathered}
ds^2=-d\ell^2+h_{ab}(\ell,y)\,dy^a dy^b,\\
n_\mu=\partial_\mu\ell,\qquad n_\mu n^\mu=-1.
\end{gathered}
\end{equation}
The first junction condition is $[h_{ab}]=0$, where $[X]=X_+|_{\mathcal H}-X_-|_{\mathcal H}$. This makes the full metric continuous in the common chart. The connection is piecewise regular, and its distributional derivative contains the curvature of the shell. Let $\Theta_\pm=\Theta(\pm\ell)$, with $\Theta$ the Heaviside function, and let $\delta_{\mathcal H}=\delta(\ell)$, normalized with respect to proper distance. For each curvature quantity below, the subscript $\mathrm{sing}$ denotes its term proportional to $\delta_{\mathcal H}$, and the regular part is the sum of its two one-sided values weighted by $\Theta_\pm$.

We use $K_{ab}=\tfrac12\partial_\ell h_{ab}$ and $K=h^{ab}K_{ab}$. Let $e^\mu{}_a=\partial x^\mu/\partial y^a$, $e^a{}_\mu=h^{ab}g_{\mu\nu}e^\nu{}_b$, $h_{\mu\nu}=g_{\mu\nu}+n_\mu n_\nu$, and $\mathcal K_{\mu\nu}=e^a{}_\mu e^b{}_\nu K_{ab}$. The adopted Riemann convention gives
\begin{align}
(R_{\mu\nu})_{\mathrm{sing}} &=\bigl([\mathcal K_{\mu\nu}]-n_\mu n_\nu[K]\bigr)\delta_{\mathcal H}, \label{eq:ricci_distribution_corrected}\\
R_{\mathrm{sing}}&=2[K]\delta_{\mathcal H}, \label{eq:scalar_distribution_corrected}\\
(G_{\mu\nu})_{\mathrm{sing}} &=\bigl([\mathcal K_{\mu\nu}]-h_{\mu\nu}[K]\bigr)\delta_{\mathcal H}. \label{eq:einstein_distribution_corrected}
\end{align}
The normal has negative norm, which accounts for the factor of two in the singular Ricci scalar. The global Einstein equation is
\begin{equation}
\begin{aligned}
G_{\mu\nu}-\Lambda g_{\mu\nu} &=\kappa^2\bigl(T^+_{\mu\nu}\Theta_+ +T^-_{\mu\nu}\Theta_-+\mathcal S_{\mu\nu}\delta_{\mathcal H}\bigr),\\
\mathcal S_{\mu\nu}&=e^a{}_\mu e^b{}_\nu S_{ab},
\end{aligned}
\label{eq:globalfull}
\end{equation}
where $T^\pm_{\mu\nu}$ are the bulk Maxwell stresses and $S_{ab}$ is the surface stress tensor. The coefficient of $\delta_{\mathcal H}$ gives the Israel condition in our conventions \cite{Israel1966},
\begin{equation}
\kappa^2 S^a{}_b=[K^a{}_b]-\delta^a_b[K]. \label{eq:israel_distrib}
\end{equation}
A discontinuity in $K$ is allowed in Einstein gravity. The equations contain only linear curvature distributions. For an arbitrary finite collection of disjoint shells, the singular contributions add, with an independent Israel condition at each interface. These are the standard distributional relations for a nonnull hypersurface \cite{MarsSenovilla1993}. Their signs can be checked directly from Eqs.~\eqref{eq:G00_general} and \eqref{eq:G22_general} with $r\to\ell$, $A=N(\ell)^2$, $B=1$, and $\Sigma=w(\ell)$. The $\delta_{\mathcal H}$ terms arise only from $w''$ and $N''$ and give $(G^0{}_0)_{\rm sing}=-2[\partial_\ell w]\delta_{\mathcal H}/w$ and $(G^2{}_2)_{\rm sing}=-\bigl([\partial_\ell N]/N+[\partial_\ell w]/w\bigr)\delta_{\mathcal H}$, in agreement with Eq.~\eqref{eq:einstein_distribution_corrected} for $K^0{}_0=\partial_\ell N/N$ and $K^2{}_2=\partial_\ell w/w$.

The Maxwell equations must also hold distributionally. For $F^{\mu\nu}=F^{\mu\nu}_+\Theta_++F^{\mu\nu}_-\Theta_-$,
\begin{equation}
\nabla_\mu F^{\mu\nu}= \sum_{\pm}(\nabla_\mu F_\pm^{\mu\nu})\Theta_\pm +n_\mu[F^{\mu\nu}]\delta_{\mathcal H}. \label{eq:em_covariant_global}
\end{equation}
The jump comes from the partial derivative. The connection contributes no independent delta term. Equivalently, one may differentiate $\sqrt{-g}F^{\mu\nu}$ in the common chart, where $g=\det(g_{\mu\nu})$ is continuous. If $J_\pm^\nu$ are regular electric currents and $j_{\mathcal H}^\nu$ is the electric surface current, the inhomogeneous and homogeneous equations give
\begin{align}
\nabla_\mu F_\pm^{\mu\nu}&=J_\pm^\nu,\qquad j_{\mathcal H}^\nu=n_\mu[F^{\mu\nu}], \label{eq:maxwell_jump_new}\\
\nabla_\mu({}^\star F_\pm)^{\mu\nu}&=0,\qquad n_\mu[({}^\star F)^{\mu\nu}]=0. \label{eq:maxwell_magnetic_jump_new}
\end{align}
Here $\star$ denotes the Hodge dual with a common spacetime orientation. Antisymmetry makes $j_{\mathcal H}^\nu$ tangential. The last condition is equivalent to $[F_{ab}]=0$ for the intrinsic pullback $F_{ab}$ and excludes a magnetic monopole sheet. We use $J_\pm^\nu=0$ in the bulk and choose the flux orientations so that $j_{\mathcal H}^\nu=0$. A nonzero surface current would require a corresponding charged surface sector.

\section{\texorpdfstring{Bulk Geometry and Thin-Shell Matching}{Bulk Geometry and Thin-Shell Matching}}
\label{sec:general_solution_A}

We now impose the auxiliary parametrization
\begin{equation}
B(r)=\frac{k(r)}{A(r)}, \label{eq:B_k_over_A}
\end{equation}
where $k(r)=A(r)B(r)$ is an auxiliary function. The mixed Einstein tensor components become
\begin{align}
G^0_{\ 0}&=-\frac{1}{\Sigma^2k^2} \Big[2A\Sigma k\Sigma''-A\Sigma\Sigma'k' +A k\Sigma'^2 \nonumber\\
&\quad +\Sigma k A'\Sigma'-k^2\Big], \label{eq:G00_k} \\[3pt]
G^1_{\ 1}&=-\frac{A\Sigma'^2+\Sigma A'\Sigma'-k}{\Sigma^2k}, \label{eq:G11_k} \\[3pt]
G^2_{\ 2}=G^3_{\ 3}&=-\frac{1}{4\Sigma k^2} \Big[4Ak\Sigma''-2A\Sigma'k'+2\Sigma kA'' \nonumber\\
&\quad -\Sigma A'k'+4kA'\Sigma'\Big]. \label{eq:G22_k}
\end{align}
Since \(T^0_{\ 0}=T^1_{\ 1}\), the difference between \eqref{eq:E00_general} and \eqref{eq:E11_general} gives
\begin{equation}
\mathcal{E}^0_{\ 0}-\mathcal{E}^1_{\ 1}=0 \quad\Longrightarrow\quad 2k\Sigma''-k'\Sigma'=0. \label{eq:k_equation}
\end{equation}
The solution is
\begin{equation}
k(r)=k_1\Sigma'(r)^2, \label{eq:k_solution}
\end{equation}
where \(k_1\) is a constant. The integration is performed on a monotonic branch of \(\Sigma(r)\), where \(\Sigma'(r)\neq 0\); other monotonic branches must be treated as separate coordinate patches; at $\Sigma'=0$ the original radial chart is degenerate and a physical extension requires an explicit junction construction. Therefore
\begin{equation}
B(r)=\frac{k_1\Sigma'(r)^2}{A(r)}. \label{eq:B_restriction}
\end{equation}
The difference of the temporal and angular field equations gives
\begin{equation}
\begin{aligned}
A''-\frac{\Sigma''}{\Sigma'}A' -\frac{2\Sigma'^2}{\Sigma^2}A ={}&k_1\Sigma'^2 \left(\frac{4Q^2}{\Sigma^4}-\frac{2}{\Sigma^2}\right),
\end{aligned}
\label{eq:edop}
\end{equation}
defining  \( Y = \frac{A}{\Sigma^2}\) we can write \eqref{eq:edop} as
\begin{equation}
\begin{aligned}
\frac{d}{dr}\left(\frac{\Sigma^4}{\sqrt{k}}Y'\right) =\sqrt{k}\left(\frac{4Q^2}{\Sigma^2}-2\right).
\end{aligned}
\end{equation}
Integrating the above equation yields
\begin{equation}
A(r)=k_1+\frac{k_1Q^2}{\Sigma(r)^2} +a_2\Sigma(r)^2- \frac{a_1\sqrt{k_1}}{3\Sigma(r)}. \label{eq:A_general_constants}
\end{equation}
The constants $a_1$ and $a_2$ arise from the reduced second-order equation. The remaining first-order Einstein equation fixes \(a_2=-k_1\Lambda/3\); the coefficient of \(1/\Sigma\) is the mass integration constant. A Lorentzian static branch requires \(k_1>0\). We determine the integration constants using an outward-increasing radial chart,
\begin{equation}
\operatorname{Sign}\left[\Sigma'(r)\right]=1. \label{eq:branch_sign}
\end{equation}

A constant rescaling of the static time coordinate permits the standard RN--(A)dS normalization $k_1=1$ (with $k_1>0$). Identifying the mass integration constant through the geometrized mass parameter $M$, and using the value of $a_2$ fixed above, the constants become
\begin{equation}
k_1=1, \qquad a_1=6M, \qquad a_2=-\frac{\Lambda}{3}, \label{eq:constants_physical}
\end{equation}
and we obtain
\begin{equation}
\begin{aligned}
&A(r)=1-\frac{2M}{\Sigma(r)} +\frac{Q^2}{\Sigma(r)^2} -\frac{\Lambda}{3}\Sigma(r)^2, \\
& B(r)=\frac{\Sigma'(r)^2}{A(r)}.
\end{aligned}
\label{eq:general_metric_sigma}
\end{equation}

\subsection{Areal radius and timelike matching}
\label{sec:junctions}
Let $w=\Sigma(r)$. The line element can be written as
\begin{equation}
\begin{aligned}
ds^2&=f(w)dt^2-\frac{dw^2}{f(w)}-w^2d\Omega^2,\\
f(w)&=1-\frac{2M}{w}+\frac{Q^2}{w^2}-\frac{\Lambda w^2}{3},
\end{aligned}
\label{eq:bulk_areal_lapse}
\end{equation}
where $f$ is the lapse function in areal coordinates and $d\Omega^2=d\theta^2+\sin^2\theta\,d\phi^2$ is the unit-sphere metric. With $k_1=1$, the determinant in the original parametrization is $-\Sigma'^2\Sigma^4\sin^2\theta$. Away from the angular coordinate poles the parametrization therefore degenerates at $\Sigma'=0$.

The obstruction to a smooth bounce is independent of the radial coordinate. For a radial null geodesic, let $k^\mu=dx^\mu/d\lambda$, where $\lambda$ is affine, and let $\vartheta=(2/w)\,dw/d\lambda$ be the expansion of the spherical light front. Spherical symmetry gives zero shear and twist. The Raychaudhuri equation and the Einstein equation give
\begin{equation}
\frac{d^2w}{d\lambda^2} =-\frac{w}{2}R_{\mu\nu}k^\mu k^\nu =-\frac{\kappa^2 w}{2}T_{\mu\nu}k^\mu k^\nu . \label{eq:radial_focusing}
\end{equation}
The Maxwell stress obeys $T_{\mu\nu}k^\mu k^\nu=0$ for radial $k^\mu$. Thus $w$ is affine-linear on a smooth radial null segment and cannot have an isolated strict minimum there. This argument is valid through a regular horizon and allows the separate possibility of constant-radius electrovacua \cite{Bertotti1959,Robinson1959,Nariai1951,PlebanskiHacyan1979,ConstantRadiusClass}. For a proposed nonzero minimum formed by joining two increasing-$w$ sides, the required change in $dw/d\lambda$ is supplied by the singular stress on the junction.

For the explicit single-throat construction, consider two identical retained regions whose areal radius increases away from a static timelike junction at $w=a_0>0$, with $f(a_0)>0$. The shell coordinates are $y^a=(\tau,\theta,\phi)$, where $\tau$ is its proper time, $d\tau=\sqrt{f(a_0)}\,dt$. The induced metric is $d\tau^2-a_0^2d\Omega^2$. In the signed-distance convention of Sec.~\ref{sec:distribution}, $\partial_\ell w|_{0^\pm}=\pm\sqrt{f(a_0)}$. Spherical symmetry requires equal angular pressures, so
\begin{equation}
S^a{}_b=\operatorname{diag}(\sigma,-P_t,-P_t), \label{eq:surface_fluid_tensor}
\end{equation}
where $\sigma$ is the surface energy density and $P_t$ is the tangential pressure. The shell has zero normal pressure and carries no independent intrinsic gauge field.

\subsection{Source-free dyonic matching}
\label{sec:dyonic_orientation}
We now specify the electromagnetic identification used for the reflection-symmetric minimum-radius throat. On each copy introduce an outward-increasing areal coordinate $w_{\mathrm{side},\pm}\geq a_0$ and a common time coordinate $t$ at the static shell. In a common oriented Gaussian chart $\ell$, the two radial orientations satisfy $\partial_\ell w_{\mathrm{side},+}|_{\mathcal H}=+\sqrt{f(a_0)}$ and $\partial_\ell w_{\mathrm{side},-}|_{\mathcal H}=-\sqrt{f(a_0)}$. Take the local dyonic two-forms, with the same orientation of the angular sphere on both sides, to be
\begin{equation}
F_\pm=\frac{q_{e\pm}}{w_{\mathrm{side},\pm}^2} \,dt\wedge dw_{\mathrm{side},\pm} +q_{m\pm}\sin\theta\,d\theta\wedge d\phi. \label{eq:two_side_dyonic}
\end{equation}
A source-free junction is obtained by the explicit assignment
\begin{equation}
q_{e+}=-q_{e-}\equiv q_e,\qquad q_{m+}=q_{m-}\equiv q_m. \label{eq:dyonic_sourcefree_assignment}
\end{equation}
The signs of the electric charge parameters in Eq.~\eqref{eq:dyonic_sourcefree_assignment} refer to the two \emph{outward} areal coordinates, not to one globally oriented radial coordinate. Consequently $[F_{t\ell}]=0$ and $[F_{\theta\phi}]=0$ in the common Gaussian frame. Since the induced metric is continuous, the distributional conditions
\begin{equation}
j_{\mathcal H}^{\nu}=n_\mu[F^{\mu\nu}]=0, \qquad [F_{ab}]=0 \label{eq:sourcefree_Maxwell_matching}
\end{equation}
are satisfied; the second equality is the tangential form of the homogeneous Bianchi junction condition. In particular, the fluid used in the radial-stability calculation is neutral and need not provide an electric surface current. The metric depends only on $Q^2=q_e^2+q_m^2$ and is identical on both sides. Alternative identifications, such as equal outward electric charge parameters, generally require a nonzero surface current and an additional consistent charged surface sector, and are not part of the source-free example analyzed here. Local potentials can be chosen on angular patches for the monopole term; the two-form and its matching are the globally relevant quantities. The field matrix of Eq.~\eqref{eq:Fdd_matrix}, whose electric entry contains $\sqrt{AB}=\sqrt{k_1}\,|\Sigma'|$, realizes this identification automatically in the $r$ chart when $r$ increases across the shell and $q_e$ is the same constant in that chart.

For a moving spherical shell, the matching can be checked in its orthonormal rest frame. The radial electric component is invariant under radial boosts, and the angular magnetic two-form is unchanged. The neutral-shell choice is therefore compatible with the radial perturbations considered below.

\subsection{Surface fluid and radial stability}
\label{sec:fluid_stability}
For a moving symmetric throat write $a=a(\tau)$, with equilibrium radius $a_0$. The Israel condition fixes the equilibrium density $s_0=\sigma(a_0)$ and pressure $p_0=P_t(a_0)$, with $f_0=f(a_0)>0$ and $f'_0=(df/dw)_{a_0}$,
\begin{equation}
\begin{aligned}
s_0&=-\frac{4\sqrt{f_0}}{\kappa^2a_0},\\
p_0&=\frac1{\kappa^2}\left[\frac{f'_0}{\sqrt{f_0}}+\frac{2\sqrt{f_0}}{a_0}\right].
\end{aligned}
\label{eq:fluid_israel_data}
\end{equation}
We impose the linear barotropic constitutive law
\begin{equation}
P_t(\sigma)=p_0+\beta_t^2(\sigma-s_0),\qquad 0\le\beta_t^2\le1, \label{eq:fluid_eos}
\end{equation}
where $\beta_t^2=(dP_t/d\sigma)_{a_0}$ is held fixed under perturbations. Because the surface fluid violates the NEC (Sec.~\ref{sec:energy_conditions}), $\beta_t^2$ need not be the square of a physical sound speed \cite{PoissonVisser1995}. The range $0\le\beta_t^2\le1$ is therefore adopted as a conventional window of effective slopes, not as a causality or hyperbolicity condition. With zero net normal energy flux, intrinsic conservation gives
\begin{equation}
D_aS^a{}_b=0,\qquad \dot\sigma+2(\sigma+P_t)\frac{\dot a}{a}=0 ,
\end{equation}
where $D_a$ is the covariant derivative of the induced metric and a dot denotes $d/d\tau$ in the shell dynamics. The Maxwell stress is proportional to the metric in the time--radial two-plane, so its contraction with the shell velocity and normal vanishes. The linear constitutive law then integrates to
\begin{equation}
\sigma(a)=\frac{\beta_t^2s_0-p_0}{1+\beta_t^2}+\frac{s_0+p_0}{1+\beta_t^2} \left(\frac{a_0}{a}\right)^{2(1+\beta_t^2)}. \label{eq:fluid_density_radius}
\end{equation}
This tangential surface fluid has no independent radial sound speed.

For a moving symmetric shell $a=a(\tau)$, Israel's equations give
\begin{equation}
\begin{aligned}
\sigma&=-\frac4{\kappa^2a}\sqrt{f(a)+\dot a^2},\\
P_t&=\frac2{\kappa^2}\left[ \frac{\ddot a+f'(a)/2}{\sqrt{f(a)+\dot a^2}} +\frac{\sqrt{f(a)+\dot a^2}}a\right].
\end{aligned}
\label{eq:fluid_moving_israel}
\end{equation}
Consequently $\dot a^2+V(a)=0$, with
\begin{equation}
V(a)=f(a)-\frac{\kappa^4a^2\sigma(a)^2}{16}, \label{eq:fluid_potential}
\end{equation}
where $\sigma(a)$ is given by Eq.~\eqref{eq:fluid_density_radius}. The equilibrium satisfies $V(a_0)=V'(a_0)=0$, with primes on $V$ denoting differentiation with respect to $a$. Its curvature is
\begin{equation}
V''(a_0)=\mathcal A(a_0)+\mathcal B(a_0)\beta_t^2, \label{eq:fluid_vpp}
\end{equation}
with
\begin{equation}
\begin{aligned}
\mathcal A(a)&=f''-\frac{f'^2}{2f}+\frac{f'}a-\frac{2f}{a^2},\\
\mathcal B(a)&=\frac{2f'}a-\frac{4f}{a^2}.
\end{aligned}
\label{eq:fluid_AB}
\end{equation}
In the inner static region $0<a_0<w_-$ of a subextremal RN--AdS solution, $f_0>0$, $f'_0<0$ and hence $\mathcal B(a_0)<0$. Equation~\eqref{eq:stability_nec_link} relates this sign to the tangential null contraction at the shell. A stable interval in the adopted slope range exists precisely when $\mathcal A(a_0)>0$ and
\begin{equation}
0\le\beta_t^2\le1,\qquad \beta_t^2<\frac{\mathcal A(a_0)}{-\mathcal B(a_0)}. \label{eq:fluid_stable_window}
\end{equation}
The strict inequality enforces $V''(a_0)>0$; the upper endpoint $\beta_t^2=1$ is allowed if it satisfies the strict stability inequality. The region $\mathcal A>0$ is nonempty but does not extend to every inner-throat radius. Indeed, for fixed nonzero $Q$ and $a\to0^+$, $\mathcal A(a)\sim 2M/a^3>0$, whereas $\mathcal B(a)\sim-8Q^2/a^4<0$, so sufficiently small $a$ admits a nonempty but shrinking window $0\le\beta_t^2<Ma/(4Q^2)[1+o(1)]$. For $M>0$ and fixed $Q\ne0$, the ratio $\mathcal A/(-\mathcal B)\sim Ma/(4Q^2)\to0$ as $a\to0^+$; hence the stable interval does not approach a finite positive width. For a radial displacement $\eta=a-a_0$, the linearized mode satisfies $\ddot\eta+\omega_r^2\eta=0$, $\omega_r^2=V''(a_0)/2>0$, where $\omega_r$ is the proper-time angular frequency. The leading charge terms cancel in $\mathcal A$ but survive in $\mathcal B$. Thus even a small positive slope can overcome the restoring term at sufficiently small radius.

For a concrete subextremal RN--AdS example, take $M=1$, $Q=0.9$, $\Lambda=-0.03$, $\kappa^2=8\pi$, $a_0=0.2$ and $\beta_t^2=0.02$. The inner horizon is $w_-\simeq0.565283>a_0$. Israel matching gives $s_0\simeq-2.669157$ and $p_0\simeq-0.474405$. Direct evaluation yields $\mathcal A(a_0)\simeq178.999858$, $\mathcal B(a_0)=-2650$, and
\begin{equation}
V''(a_0)\simeq125.999858>0,\qquad \omega_r\simeq7.93725. \label{eq:fluid_numerical_example}
\end{equation}
The stable slope interval is $0\le\beta_t^2<0.0675471$. This criterion concerns linear radial stability of the effective shell. With the bulk parameters and the surface conservation constant fixed at their equilibrium values, $V(a)>0$ for sufficiently small nonzero displacements when $V''(a_0)>0$. The same zero-level constraint then admits only the static solution locally. The frequency in Eq.~\eqref{eq:fluid_numerical_example} characterizes the linear restoring response. Microscopic fluid hyperbolicity, nonspherical perturbations, and the stability of the RN--AdS Cauchy horizon are separate questions.

\subsection{Surface energy and radial null defocusing}
\label{sec:energy_conditions}
The radial null focusing equation in Sec.~\ref{sec:junctions} isolates the source of defocusing. The bulk Maxwell stress satisfies the null, weak, dominant, and strong energy conditions (NEC, WEC, DEC, and SEC). In an orthonormal frame adapted to the symmetry, its density and principal pressures are
\begin{equation}
\rho=\frac{Q^2}{\kappa^2w^4},\qquad p_r=-\rho,\qquad p_t=\rho. \label{eq:bulk_energy_density}
\end{equation}
In particular, it saturates the radial NEC. Here the cosmological constant is kept on the geometric side of the field equations. It drops out of null contractions.

Let $s_0<0$ and $p_0$ be the equilibrium surface density and tangential pressure in Eq.~\eqref{eq:fluid_israel_data}. With $f_0=f(a_0)$ and $f_0'=f'(a_0)$,
\begin{equation}
\begin{aligned}
s_0+p_0&=\frac{f_0'-2f_0/a_0}{\kappa^2\sqrt{f_0}},\\
s_0-p_0&=-\frac{f_0'+6f_0/a_0}{\kappa^2\sqrt{f_0}},\\
s_0+2p_0&=\frac{2f_0'}{\kappa^2\sqrt{f_0}} .
\end{aligned}
\label{eq:fluid_energy_conditions}
\end{equation}
For a subextremal RN--AdS inner shell, $f_0>0$ and $f_0'<0$. The derivative sign follows from $w^3 f'(w)/2=Mw-Q^2-\Lambda w^4/3$, which increases strictly with $w$ for $M>0$ and $\Lambda\leq0$ and is negative at $w_-$. The intrinsic $(2+1)$-dimensional NEC fails because $s_0+p_0<0$. The WEC, DEC, and SEC consequently fail as well. The DEC would require $s_0\geq|p_0|$, and the intrinsic SEC would require $s_0+p_0\geq0$ and $p_0\geq0$. The singular part of the four-dimensional strong-energy contraction for the static shell observer is $(s_0+2p_0)\delta(\ell)/2$, which is negative.

For a null vector $k^\mu$ at the shell, let $\alpha$ be the angle between its spatial direction and the normal in the static orthonormal frame. Thus $(k^{\hat\ell})^2=(k^{\hat t})^2\cos^2\alpha$. Since the shell has zero normal pressure, its singular null contraction is
\begin{equation}
\bigl(T_{\mu\nu}k^\mu k^\nu\bigr)_{\rm shell} =(k^{\hat t})^2\bigl(s_0+p_0\sin^2\alpha\bigr)\delta(\ell). \label{eq:shell_oblique_nec}
\end{equation}
The angular factor interpolates between $s_0$ and $s_0+p_0$. Both are negative, so the singular NEC fails for every null direction. Equation~\eqref{eq:shell_oblique_nec} describes the surface distribution, including tangential null directions. The affine integral below applies to a transverse crossing.

The connection between null flare-out and the NEC is familiar from smooth wormhole throats \cite{HochbergVisser1998}. Here it takes the form of an exact jump. Let $\lambda$ be an affine parameter along a radial null geodesic and $E=f\dot t$ its Killing constant with a common time normalization on the two sides. For a single crossing at $\lambda_0$, the delta function pulls back as $\delta(\ell(\lambda))=\delta(\lambda-\lambda_0)/|\dot\ell|_0$, with $|\dot\ell|_0=|E|/\sqrt{f_0}$. Therefore
\begin{equation}
\mathcal I_{\rm rad}\equiv \int_{\rm crossing}T_{\mu\nu}k^\mu k^\nu\,d\lambda =s_0\,\frac{|E|}{\sqrt{f_0}} =-\frac{4|E|}{\kappa^2a_0}. \label{eq:radial_shell_null_integral}
\end{equation}
The electrovacuum segments add zero for radial null geodesics. The integral is local to one crossing. An averaged null energy integral on a complete radial geodesic would sum all its transverse shell intersections. Integrating the radial Raychaudhuri equation gives the expansion increase
\begin{equation}
\Delta\vartheta=-\kappa^2\mathcal I_{\rm rad} =\frac{4|E|}{a_0}, \label{eq:expansion_shell_jump}
\end{equation}
in agreement with $\dot w=-|E|$ just before crossing and $\dot w=|E|$ just after it.

The null integral and the proper energy of the layer measure different properties \cite{VisserKarDadhich2003}. The latter is
\begin{equation}
\mathcal E_{\rm shell}=4\pi a_0^2s_0 =-\frac{16\pi a_0\sqrt{f_0}}{\kappa^2}. \label{eq:proper_shell_energy}
\end{equation}
As $a_0\to w_-^-$ at fixed bulk parameters, the proper energy tends to zero, while $\mathcal I_{\rm rad}/|E|\to-4/(\kappa^2w_-)$ and $p_0\sim f'(w_-)/(\kappa^2\sqrt{f_0})$ diverges. These are limits within the timelike family. As $a_0\to0$ at fixed nonzero charge, $\mathcal E_{\rm shell}\to-16\pi|Q|/\kappa^2$, while the magnitude of the normalized null integral grows as $1/a_0$.

Finally, the same tangential null contraction enters the radial response:
\begin{equation}
\mathcal B(a_0)=\frac{2\kappa^2\sqrt{f_0}}{a_0}(s_0+p_0)<0. \label{eq:stability_nec_link}
\end{equation}
The sign explains why increasing the barotropic slope reduces $V''(a_0)$ in the inner static region. The equilibrium violation and linear radial stability can therefore coexist, with the former fixing the sign of the slope-dependent term in the latter.

\section{Choices of the Areal Radius}
\label{sec:sigma_models}

We consider a one-parameter family of areal-radius profiles $\Sigma(r)$, its Simpson--Visser member, and a profile with multiple extrema. Equation~\eqref{eq:general_metric_sigma} gives the same RN--(A)dS metric in the areal coordinate $w=\Sigma(r)$ on each monotonic branch at fixed $M$, $Q$, and $\Lambda$. The profiles parametrize different coordinate intervals and identify candidate radii for matching. The retained patches and the junction identifications determine the resulting spacetime.

On each nondegenerate branch, the Killing horizons are determined by the zeros of $A(r)$, whereas the extrema of $\Sigma(r)$ identify candidate junction surfaces. These features need not coincide. The local matching equations apply at each interface in any finite collection of disjoint junctions with compatible retained RN--(A)dS patches. The interpretation of an extremum as a physical throat depends on the causal character of the hypersurface, the orientation of the retained bulk regions, and the corresponding Israel and Maxwell junction conditions.

\begin{figure}[t]
    \centering
    \includegraphics[width=\columnwidth]{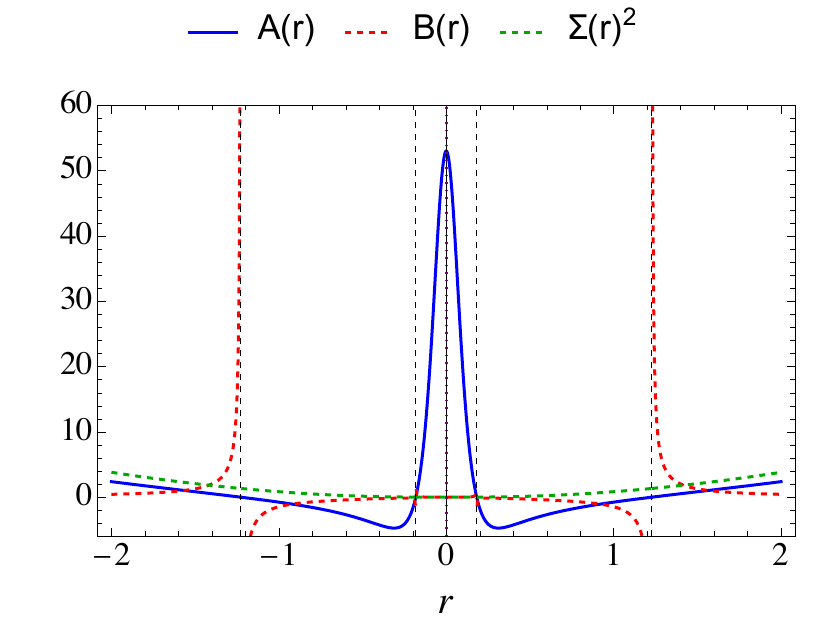}
\caption{Radial profiles of the metric functions $A_1(r)$ and $B_1(r)$, together with $\Sigma_1(r)^2$, for $M=1.2$, $Q=0.5$, $\Lambda=-2$, $a_{\mathrm p}=0.5$, and $\lambda_1=0.1$. The black dashed vertical lines indicate the inner and outer horizons, while the purple dotted line marks the candidate throat at $r=0$. The minimum areal radius is $w_0=0.05$, which lies below the Cauchy horizon $w_-\simeq0.109$. For a symmetric thin shell placed at this areal radius, the radially stable barotropic interval is $0\leq\beta_t^2<0.054375$. The poles of $B_1$ at the inner horizons have residues of order $10^{-3}$ and are not resolved on this scale.}
    \label{fig:A1}
\end{figure}

\subsection{\texorpdfstring{First model: $\lambda_1$ family}{First model: lambda-1 family}}

We first consider the family
\begin{equation}
\Sigma_1(r)=\frac{r^2+\lambda_1 a_{\mathrm p}^2}{\sqrt{r^2+a_{\mathrm p}^2}} . \label{eq:sigma_lambda_correct}
\end{equation}
Here, $a_{\mathrm p}$ is the profile length scale, while $\lambda_1$ is a dimensionless shape parameter. The physical junction radius equals the value of $\Sigma$ at the selected extremum. Substituting Eq.~\eqref{eq:sigma_lambda_correct} into Eq.~\eqref{eq:general_metric_sigma} gives
\begin{equation}
A_1(r)=1-\frac{2M}{\Sigma_1(r)} +\frac{Q^2}{\Sigma_1(r)^2} -\frac{\Lambda}{3}\Sigma_1(r)^2, \label{eq:A_sigma1}
\end{equation}
and
\begin{equation}
B_1(r)=\frac{\Sigma_1'(r)^2}{A_1(r)}. \label{eq:B_sigma1}
\end{equation}

The structure of the areal-radius profile depends on the parameter $\lambda_1$. Assuming $a_{\mathrm p}>0$ and $\lambda_1>0$, the first derivative of Eq.~\eqref{eq:sigma_lambda_correct} is given by
\begin{equation}
\Sigma_1'(r)= \frac{r\left[r^2+(2-\lambda_1)a_{\mathrm p}^2\right]}{(r^2+a_{\mathrm p}^2)^{3/2}}.
\end{equation}
Therefore, the stationary points satisfy
\begin{equation}
r=0,\qquad r^2=(\lambda_1-2)a_{\mathrm p}^2.
\end{equation}
The second derivative at the origin is
\begin{equation}
\Sigma_1''(0)=\frac{2-\lambda_1}{a_{\mathrm p}}.
\end{equation}
For $0<\lambda_1<2$, the areal radius possesses a single minimum at $r=0$, with $\Sigma_1(0)=\lambda_1 a_{\mathrm p}$. At $\lambda_1=2$, the origin remains a degenerate minimum, characterized by $\Sigma_1'(0)=\Sigma_1''(0)=0$. For $\lambda_1>2$, however, the origin becomes a local maximum, while two symmetric minima emerge at
\begin{equation}
r_{\pm}=\pm a_{\mathrm p}\sqrt{\lambda_1-2},
\end{equation}
with the corresponding areal radius
\begin{equation}
\Sigma_1(r_{\pm})=2a_{\mathrm p}\sqrt{\lambda_1-1}.
\end{equation}

Thus, varying $\lambda_1$ allows the areal-radius profile to interpolate between a configuration with a single minimum and one with two minima separated by a central maximum. These extrema represent candidate junction surfaces rather than automatically defining physical throats. In particular, a timelike junction requires $A_1(r_i)>0$, together with a consistent identification of the retained bulk regions and the corresponding Israel and Maxwell junction conditions. Consequently, the additional minima do not by themselves establish the existence of a globally regular or stable multiple-throat spacetime.

On each nondegenerate branch, the horizon condition is $A_1(r_h)=0$. For $\Lambda=0$, the corresponding areal radii are
\begin{equation}
\Sigma_{h\pm}=M\pm\sqrt{M^2-Q^2}, \label{eq:sigma_h_pm}
\end{equation}
provided $M^2\geq Q^2$. The associated coordinate locations are obtained by solving
\begin{equation}
\frac{r_h^2+\lambda_1a_{\mathrm p}^2}{\sqrt{r_h^2+a_{\mathrm p}^2}} =\Sigma_{h\pm}. \label{eq:horizon_lambda_coordinate}
\end{equation}
Whether both radii correspond to distinct horizons in the chosen coordinate domain depends on the range of $\Sigma_1(r)$ and on the parameters of the model.

Figure~\ref{fig:A1} illustrates the metric functions for a representative choice of parameters. The zeros of \(A_1(r)\) identify the candidate horizon locations, while \(B_1(r)\) diverges at these points for simple zeros of \(A_1(r)\) with $\Sigma_1'(r_h)\neq 0$. This divergence reflects the static coordinate representation; its physical interpretation requires a regular chart and, where appropriate, an extension across the horizon.

As a complementary illustration, we may vary $\lambda_1$ while keeping the remaining parameters fixed at the values adopted in Fig.~\ref{fig:A1}. For $\lambda_1>2$, the two local minima have areal radius $w_{\min}=2a_{\mathrm p}\sqrt{\lambda_1-1}$. Since the inner and outer horizons are located at $w_-\simeq0.109172$ and $w_+\simeq1.155388$, respectively, these minima lie between the horizons for $2<\lambda_1<2.33492$. For $\lambda_1>2.33492$, they instead lie outside the event horizon, where timelike junctions may be considered. However, the existence of these minima alone does not establish a globally consistent or radially stable multiple-throat configuration.

\subsection{\texorpdfstring{Simpson--Visser areal-radius profile: $\lambda_1=1$}{Simpson--Visser areal-radius profile}}

For $\lambda_1=1$, the first model reduces to the familiar Simpson--Visser areal radius,
\begin{equation}
\Sigma_{SV}(r)=\sqrt{r^2+a_{\mathrm p}^2}. \label{eq:sigma_lambda_one}
\end{equation}
The metric functions become
\begin{equation}
A_{SV}(r)=1-\frac{2M}{\sqrt{r^2+a_{\mathrm p}^2}} +\frac{Q^2}{r^2+a_{\mathrm p}^2} -\frac{\Lambda}{3}(r^2+a_{\mathrm p}^2), \label{eq:A_lambda_one}
\end{equation}
and
\begin{equation}
B_{SV}(r)=\frac{r^2}{(r^2+a_{\mathrm p}^2)A_{SV}(r)}. \label{eq:B_lambda_one}
\end{equation}
The horizon locations follow from $A_{SV}(r_h)=0$. For $\Lambda=0$, they can equivalently be expressed as
\begin{equation}
r_h=\pm\sqrt{\Sigma_{h\pm}^2-a_{\mathrm p}^2}, \label{eq:horizon_lambda_one}
\end{equation}
whenever the quantity under the square root is non-negative. The number and location of horizons therefore depend on the parameters, as well as on the radial domain being considered. For $M=1.2$, $Q=0.5$, $\Lambda=-2$ and $a_{\mathrm p}=0.5$ the minimum would be spacelike, since $f(0.5)=-2.633\ldots<0$. We therefore display $a_{\mathrm p}=0.05$, for which $f(0.05)\simeq53>0$, the minimum lies in the inner static region ($w_-\simeq0.109$), and $\mathcal A/(-\mathcal B)\simeq0.054$ gives a positive local barotropic stability interval.

The areal radius has a minimum at $r=0$, where $\Sigma_{SV}(0)=a_{\mathrm p}$. Thus, for $a_{\mathrm p}>0$, the surface $r=0$ is a candidate throat; its causal character and its relation to any horizon are determined by the metric functions.

\begin{figure}[t]
    \centering
    \includegraphics[width=\columnwidth]{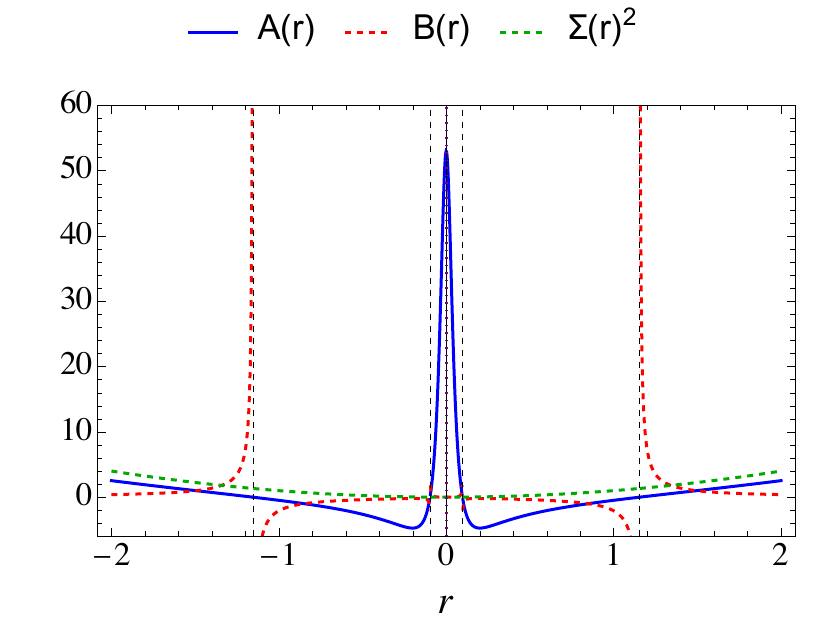}
\caption{Metric functions $A(r)$ and $B(r)$, together with $\Sigma_{SV}^2(r)$, for $M=1.2$, $Q=0.5$, $\Lambda=-2$, and $a_{\mathrm p}=0.05$. The figure is a coordinate-profile illustration; the local stability criterion must be checked separately. As in Fig.~\ref{fig:A1}, the poles of $B$ at the inner horizons are too narrow to be resolved.}
    \label{fig:A2}
\end{figure}

It is worth emphasizing that the parameter choices considered in Figs.~\ref{fig:A1} and \ref{fig:A2} yield the same minimum areal radius, $w_0=0.05$. Since both models share the same values of $M$, $Q$, and $\Lambda$, their nondegenerate branches are locally isometric to the same RN--AdS geometry. Consequently, identical symmetric junctions at $w_0$ lead to physically equivalent thin-shell configurations.

Nevertheless, this equivalence does not exclude more elaborate global constructions involving multiple throats. In particular, the first model develops two local minima for $\lambda_1>2$, while the multiple-extrema profile considered below provides further candidate junction surfaces. Such configurations may be assembled from distinct RN--(A)dS regions, provided that the retained branches, junction orientations, and Israel and Maxwell matching conditions are consistently specified at every interface. Therefore, the possibility of multiple throats is associated with the global junction structure, rather than with the radial parametrization alone.

\subsection{Multiple-extrema candidate profiles}

Finally, we consider an areal-radius function with several localized radial deformations:
\begin{equation}
\begin{aligned}
\Sigma_m(r)=\Biggl\{r^2+&a_{\mathrm p}^2\Biggl[1 +\sum_{i=1}^{4}\frac{c_2}{c_3+(r-2i\,\ell_{\mathrm p})^2}\\
&+\sum_{i=1}^{4}\frac{c_2}{c_3+(r+2i\,\ell_{\mathrm p})^2} \Biggr]\Biggr\}^{1/2}.
\end{aligned}
\label{eq:sigma_multi_correct}
\end{equation}
The positive length $\ell_{\mathrm p}$ fixes the spacing $2\ell_{\mathrm p}$, while $i=1,\dots,4$ indexes the positive and negative offsets. Both $c_2$ and $c_3$ have dimensions of length squared. The numerical example uses $\ell_{\mathrm p}$ as its unit of length. The eight additional terms modify the radial parametrization away from the central region. For suitable parameter values, the resulting function develops multiple local minima, which are only candidate throat locations until their junction data and global identifications have been specified.

The metric functions are
\begin{equation}
A_m(r)=1-\frac{2M}{\Sigma_m(r)} +\frac{Q^2}{\Sigma_m(r)^2} -\frac{\Lambda}{3}\Sigma_m(r)^2, \label{eq:A_multi_correct}
\end{equation}
and
\begin{equation}
B_m(r)=\frac{\Sigma_m'(r)^2}{A_m(r)}. \label{eq:B_multi_correct}
\end{equation}
As in the previous cases, the horizons are determined by $A_m(r_h)=0$, while the candidate throat locations are found from the extrema of $\Sigma_m(r)$. Their number and positions depend on the parameters $a_{\mathrm p}$, $c_2$, and $c_3$.

\begin{figure}[t]
    \centering
    \includegraphics[width=\columnwidth]{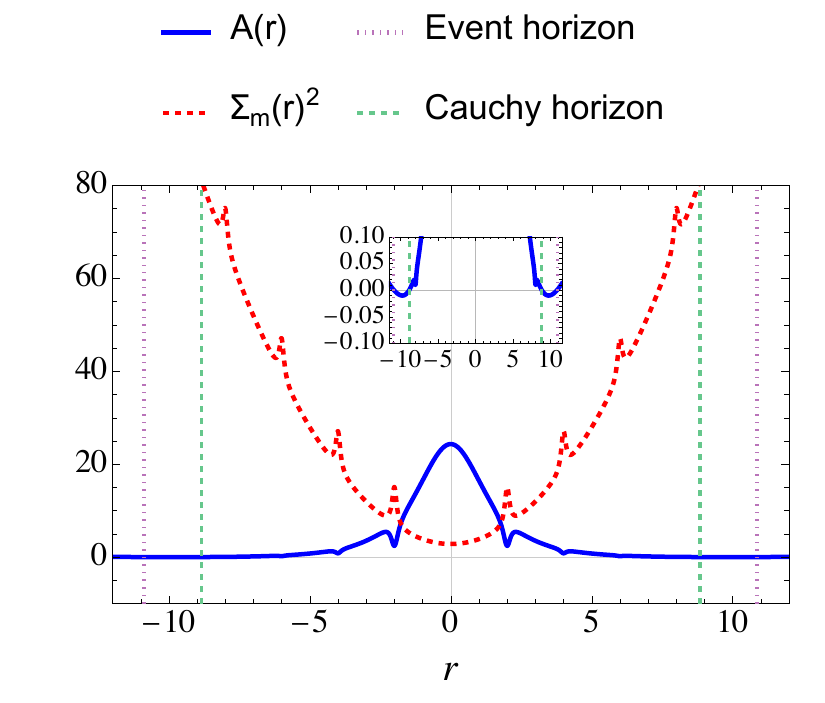}
\caption{Radial functions displayed in the numerical example, including the areal-radius profile $\Sigma_m^2(r)$, for $M=10$, $Q=9.95$, $\Lambda=0$, $a_{\mathrm p}=Q/6$, $c_2=0.03$, and $c_3=0.01$.}
    \label{fig:A4}
\end{figure}

Figure~\ref{fig:A4} displays the radial profiles for a parameter choice with multiple extrema. Local minima of $\Sigma_m$ are candidate throats, while local maxima are candidate caps; neither type is automatically a valid timelike interface. Each proposed gluing must be checked separately for $f(\Sigma_m(r_i))>0$ and for the appropriate orientation of its normal. The numerical profile alone does not establish a single globally matched multi-throat solution. In particular, the plotted parameters have subextremal RN horizons $w_\pm=10\pm\sqrt{100-9.95^2}$, and candidate minima must be compared with these areal radii before any static-throat interpretation. All 17 extrema in the symmetric example lie below the inner horizon and are timelike candidate interfaces; however, the outermost minimum and outermost maximum have $\mathcal A<0$ and cannot be individually stabilized by a barotropic slope in $[0,1]$. Thus the plotted sequence does not furnish a wholly radially stable multi-interface configuration.

\subsection{Independent surface fluids}
For a proposed arrangement with a finite number $N$ of disjoint timelike junctions, the local conditions are imposed separately at the interfaces $\mathcal H_i$, $i=1,\ldots,N$, at equilibrium areal radii $a_{i0}$. Let $a_i=a_i(\tau_i)$, where $\tau_i$ is proper time on shell $i$. Each equilibrium junction supports its own surface stress tensor $S^{a}{}_{b(i)}=\operatorname{diag}(s_i,-p_i,-p_i)$. Spherical symmetry requires equality of the two angular pressures on each shell, but does not require the fluids on different shells to have identical constitutive laws. We may therefore prescribe independently
\begin{equation}
P_{t,i}(\sigma_i)=p_i+\beta_{t,i}^2(\sigma_i-s_i), \qquad 0\leq\beta_{t,i}^2\leq1. \label{eq:multi_shell_eos}
\end{equation}
Here $s_i$ and $p_i$ are fixed by the orientation-dependent Israel jumps at $\mathcal H_i$; they are not freely adjustable once the adjacent geometries and junction orientations have been chosen. Assuming vanishing normal energy flux through each shell, intrinsic conservation yields
\begin{equation}
\sigma_i(a_i)= \frac{\beta_{t,i}^2s_i-p_i}{1+\beta_{t,i}^2}+\frac{s_i+p_i}{1+\beta_{t,i}^2} \left(\frac{a_{i0}}{a_i}\right)^{2(1+\beta_{t,i}^2)}. \label{eq:multi_shell_density}
\end{equation}
Here $\sigma_i$ is the surface density on shell $i$, $P_{t,i}$ is its tangential pressure, and $\beta_{t,i}^2$ is the corresponding equilibrium slope. For identical retained metrics on the two sides of a given shell, $f_i$ denotes their common lapse and the local effective potential is
\begin{equation}
\begin{aligned}
V_i(a_i)&=f_i(a_i)-\frac{\kappa^4a_i^2\sigma_i(a_i)^2}{16},\\
V_i''(a_{i0})&=\mathcal A_i+\mathcal B_i\beta_{t,i}^2.
\end{aligned}
\label{eq:multi_shell_potential}
\end{equation}
where $\mathcal A_i$ and $\mathcal B_i$ are defined by Eq.~\eqref{eq:fluid_AB} using $f_i$ and $a_{i0}$. For an inner static throat with $\mathcal B_i<0$, local radial stability and the adopted barotropic slope bound are simultaneously possible provided
\begin{equation}
\mathcal A_i>0,\qquad 0\leq\beta_{t,i}^2\leq1,\qquad \beta_{t,i}^2<\frac{\mathcal A_i}{-\mathcal B_i}. \label{eq:multi_shell_window}
\end{equation}
These inequalities must be checked \emph{separately} for each shell; the existence of a stable fluid at one throat does not imply stability at the remaining throats. For asymmetric junctions, the corresponding general Israel potential must be used instead of Eq.~\eqref{eq:multi_shell_potential}.

Independent equations of state allow different local responses. A connected sequence of junctions requires compatible intermediate regions, a nondegenerate atlas, and Israel and Maxwell matching at every interface. Positivity of the individual $V_i''$ does not establish the stability of coupled radial displacements, which are governed by the common linearized junction system. If $f(a_{i0})<0$, the junction is spacelike and the timelike surface-fluid model does not apply. At $f(a_{i0})=0$, a null junction formalism is required. A common equation of state would impose further compatibility conditions.

\subsection{Numerical test of the candidate junctions}
For $M=10$, $Q=9.95$, $\Lambda=0$, $a_{\mathrm p}=Q/6$, $c_2=0.03$, and $c_3=0.01$, the central minimum $r=0$ and four positive-radius local minima occur at the following approximate locations. The quoted upper limits refer only to hypothetical \emph{separately constructed symmetric} shells at the corresponding areal radii; they are not a stability test of one connected multi-shell spacetime. Since $V$ depends on $\sigma^2$, and $\sigma\to-\sigma$ together with $P_t\to-P_t$ when the retained side is reversed at fixed $\beta_t^2$, the same coefficients $\mathcal A,\mathcal B$ apply to the local maxima, where the areal radius is retained on the decreasing side.
\begin{table}[t]
\caption{Candidate local minima and separate radial-stability tests. The last candidate has no radially stable barotropic interval with $0\leq\beta_{t,i}^2\leq1$.}
\label{tab:multiple_candidates}
\begin{ruledtabular}
\begin{tabular}{cccc}
$r_i/\ell_{\mathrm p}$ & $\Sigma_m(r_i)/\ell_{\mathrm p}$ & $\mathcal A_i>0$ & $\beta_{t,i,\max}^2$\\
\hline
$0$ & $1.67591$ & yes & $\simeq0.046$\\
$2.3073$ & $2.98487$ & yes & $\simeq0.088$\\
$4.2419$ & $4.69057$ & yes & $\simeq0.152$\\
$6.2056$ & $6.54889$ & yes & $\simeq0.210$\\
$8.1809$ & $8.46371$ & no & none\\
\end{tabular}
\end{ruledtabular}
\end{table}
All five minima have $\Sigma_m(r_i)<w_-\simeq9.00125$, so the static-region requirement $f>0$ holds for these candidates. In every admissible row the stable slope is well below the adopted upper bound, $\beta_t^2\lesssim0.21$; the condition $\beta_t^2\le1$ is not the active constraint. The last candidate has $\mathcal A_i<0$ and $\mathcal B_i<0$ and cannot be radially stabilized by a linear barotropic surface fluid with $0\leq\beta_{t,i}^2\leq1$ of the stated form. The profile therefore does \emph{not} demonstrate simultaneous stability of all the throats. The intervening local maxima are not automatically wormhole throats.

Taken together, the examples show why coordinate extrema and matched hypersurfaces must be distinguished. All plots of $A(r)$, $B(r)$ and $\Sigma(r)$ represent a potentially degenerate radial parametrization. Each monotonic segment is a piece of RN--(A)dS; extrema must be replaced by explicitly matched hypersurfaces. Section~\ref{sec:geodesic_completeness} analyzes geodesic continuation through the explicit inner junction, with conditions for global completeness given in Sec.~\ref{sec:completeness}.

\section{Geodesic Extension and Completeness}
\label{sec:geodesic_completeness}

We now examine the geodesic continuation across a symmetric thin-shell junction located in the inner static region of RN--AdS, below the Cauchy horizon. Although the areal radius increases away from the shell on both sides, as in a conventional exterior--exterior thin-shell wormhole, the location of the junction inside the Cauchy horizon leads to a different global causal structure. We restrict the following global analysis to $\Lambda=-3/\ell_{\rm AdS}^2<0$, where $\ell_{\rm AdS}$ is the AdS curvature radius.

On each nondegenerate monotonic branch, $w=\Sigma(r)$ yields the RN--AdS line element
\begin{equation}
\begin{aligned}
ds^2&=f(w)dt^2-\frac{dw^2}{f(w)}-w^2d\Omega^2,\\
f(w)&=1-\frac{2M}{w}+\frac{Q^2}{w^2} +\frac{w^2}{\ell_{\rm AdS}^2}.
\end{aligned}
\label{eq:gc_bulk_metric}
\end{equation}
Assume $Q\ne0$ and parameters for which $f$ possesses two distinct, positive, simple roots $w_-<w_+$, respectively the inner (Cauchy) and outer (event) horizons of the RN--AdS branches. The lapse obeys
\begin{equation}
\begin{aligned}
f(w)&>0,&&0<w<w_-,\\
f(w)&<0,&&w_-<w<w_+,\\
f(w)&>0,&&w>w_+.
\end{aligned}
\label{eq:gc_signs}
\end{equation}
In the static construction we write $a=a_0$. The junction radius is selected in the \emph{inner static region},
\begin{equation}
0<a<w_-,\qquad f(a)>0. \label{eq:gc_inner_throat}
\end{equation}
In particular, the construction does \emph{not} require $f(w)>0$ for all $w\geq a$: the interval between the horizons is a regular nonstatic region, where the Killing vector $\partial_t$ is spacelike. The areal-radius chart becomes singular at each simple horizon, but the spacetime metric does not.

\subsection{The inner junction}
We identify two copies of the region $w\geq a$ along their timelike boundaries $w=a$, with the radial coordinate increasing away from the junction on either side. In a sufficiently small static neighborhood of the shell, a signed Gaussian proper-distance coordinate is
\begin{equation}
\ell=\pm\int_a^w\frac{du}{\sqrt{f(u)}},\qquad w(0)=a, \label{eq:gc_gaussian}
\end{equation}
and the metric takes the form
\begin{equation}
ds^2=F(\ell)dt^2-d\ell^2-w(\ell)^2d\Omega^2, \quad F(\ell)=f[w(\ell)]. \label{eq:gc_joined_metric}
\end{equation}
This Gaussian chart is \emph{local}: it must not be extended by the same integral through $w_-$, where $f$ changes sign. At the shell,
\begin{equation}
\left.\frac{dw}{d\ell}\right|_{0^\pm} =\pm\sqrt{f(a)}. \label{eq:gc_jump}
\end{equation}
The induced metric is nondegenerate and continuous, while its first normal derivatives jump according to Israel's junction conditions. Thus the glued metric is locally Lipschitz rather than globally $C^1$. Its connection has bounded one-sided limits, with no Dirac delta in the connection itself. A geodesic meeting the shell transversely has a continuation with continuous tangent; the junction contributes no impulsive change of four-velocity.

\subsection{First integrals and shell crossing}
In this section a dot denotes differentiation with respect to the affine parameter $\lambda$. For equatorial geodesics, define $g_{\mu\nu}\dot x^\mu\dot x^\nu=\varepsilon$, with $\varepsilon=1,0,-1$ for timelike, null, and spacelike geodesics. On nonnull geodesics $\lambda$ is proper time or proper length, respectively. Stationarity and spherical symmetry give
\begin{equation}
E=f(w)\dot t,\qquad L=w^2\dot\phi, \label{eq:gc_constants}
\end{equation}
on a smooth branch, and hence
\begin{equation}
\dot w^2=E^2-f(w) \left(\varepsilon+\frac{L^2}{w^2}\right). \label{eq:gc_radial_w}
\end{equation}
Here $E$ is the conserved Killing quantity, but it need not be interpreted as a positive local energy in the nonstatic interval $w_-<w<w_+$. In the local Gaussian chart,
\begin{equation}
\dot\ell^2=\frac{E^2}{F(\ell)} -\varepsilon-\frac{L^2}{w(\ell)^2}, \label{eq:gc_radial}
\end{equation}
so the shell-crossing condition reads
\begin{equation}
\dot\ell^2\big|_0= \frac{E^2}{f(a)}-\varepsilon-\frac{L^2}{a^2}. \label{eq:gc_throat}
\end{equation}
When the right-hand side is strictly positive, the geodesic crosses from one RN--AdS branch to the other in finite affine parameter, with its tangential and normal velocities continuous in the Gaussian chart. Equality describes a grazing encounter, analyzed in Sec.~\ref{sec:grazing}.

\subsection{Local integration in Gaussian coordinates}
To exhibit the continuation rather than merely infer it from the first integral, choose a common shell proper time $\tau$ and write $ds^2=N(\ell)^2d\tau^2-d\ell^2-w(\ell)^2d\Omega^2$, with $N(0)=1$ and $w(0)=a$. In the symmetric RN--AdS construction above,
\begin{equation}
N(\ell)=\sqrt{\frac{f[w(\ell)]}{f(a)}},\qquad w'(0^\pm)=\pm\sqrt{f(a)}. \label{eq:gc_local_lapse}
\end{equation}
Here $N$ is the lapse normalized at the shell, and $\tau_0$ and $\phi_0$ are the coordinates at crossing. The Killing quantity normalized at the shell is $\mathcal E=N^2\dot\tau=E/\sqrt{f(a)}$. Writing $\lambda=0$ at the interface and choosing a trajectory from $\ell>0$ to $\ell<0$, define
\begin{equation}
D_\varepsilon=\mathcal E^2-\varepsilon-\frac{L^2}{a^2}>0, \qquad \dot\ell(0)=-\sqrt{D_\varepsilon}. \label{eq:gc_D_epsilon}
\end{equation}
The geodesic equations give the one-sided Taylor expansions
\begin{equation}
\begin{aligned}
\ell(\lambda)&=-\sqrt{D_\varepsilon}\,\lambda +O(\lambda^2),\\
\tau(\lambda)&=\tau_0+\mathcal E\lambda+O(\lambda^2),\\
\phi(\lambda)&=\phi_0+\frac{L}{a^2}\lambda+O(\lambda^2),
\end{aligned}
\label{eq:gc_local_first_order}
\end{equation}
and, in the areal coordinate,
\begin{equation}
w(\lambda)=
\begin{cases}
a-\sqrt{f(a)D_\varepsilon}\,\lambda+O(\lambda^2), &\lambda<0,\\
a+\sqrt{f(a)D_\varepsilon}\,\lambda+O(\lambda^2), &\lambda>0.
\end{cases}
\label{eq:gc_local_w}
\end{equation}
Thus $w$ has a cusp as a function of the affine parameter, while $\ell$, $\tau$, $\phi$ and their first derivatives match continuously in the admissible Gaussian chart. The apparent jump in $\dot w$ does not represent an impulsive change of the geodesic tangent.

The three causal classes follow from the same formula:
\begin{equation}
\begin{aligned}
D_{\rm t}&=\mathcal E^2-1-L^2/a^2 &&(\varepsilon=1),\\
D_{\rm n}&=\mathcal E^2-L^2/a^2 &&(\varepsilon=0),\\
D_{\rm s}&=\mathcal E^2+1-L^2/a^2 &&(\varepsilon=-1).
\end{aligned}
\label{eq:gc_three_classes}
\end{equation}
Each class crosses transversely precisely when its respective $D$ is positive. In particular, radial null geodesics with $L=0$ and $\mathcal E>0$ obey $w(\lambda)=a+\mathcal E\sqrt{f(a)}|\lambda|+O(\lambda^2)$. These are local results and do not require integration through the nonstatic interval between the horizons.

The second-order terms distinguish the two sides. Denote $f_a=f(a)$ and $f_a'=f'(a)$. The normal geodesic equation is
\begin{equation}
\ddot\ell=-\frac{N'}{N^3}\mathcal E^2 +\frac{w'}{w^3}L^2, \label{eq:gc_normal_acceleration}
\end{equation}
so that
\begin{equation}
\ddot\ell(0^\pm)=\pm\sqrt{f_a} \left(\frac{L^2}{a^3} -\frac{\mathcal E^2 f_a'}{2f_a}\right). \label{eq:gc_acceleration_jump}
\end{equation}
Consequently, on each side,
\begin{equation}
\ell(\lambda)=-\sqrt{D_\varepsilon}\,\lambda +\frac12\ddot\ell(0^\pm)\lambda^2+O(|\lambda|^3), \label{eq:gc_local_second_order}
\end{equation}
where the $+$ coefficient applies for $\lambda<0$ and the $-$ coefficient for $\lambda>0$. The tangent is continuous, but the second derivative need not be. These expansions hold for the locally Lipschitz joined metric and do not assert smoothness of the curvature at the shell.

For completeness, the same calculation applies to an asymmetric RN--AdS/RN--AdS junction with parameters $(M_\pm,Q_\pm, \Lambda_\pm)$ and $f_\pm(a)>0$. The common shell time obeys $d\tau=\sqrt{f_\pm(a)}\,dt_\pm$, and
\begin{equation}
\mathcal E=\frac{E_+}{\sqrt{f_+(a)}} =\frac{E_-}{\sqrt{f_-(a)}},\qquad L_+=L_-=L. \label{eq:gc_asymmetric_matching}
\end{equation}
Writing $F_\pm=f_\pm(a)$, the local areal-radius expansion becomes
\begin{equation}
w(\lambda)=
\begin{cases}
a-\sqrt{F_+D_\varepsilon}\,\lambda+O(\lambda^2), &\lambda<0,\\
a+\sqrt{F_-D_\varepsilon}\,\lambda+O(\lambda^2), &\lambda>0,
\end{cases}
\label{eq:gc_asymmetric_local_w}
\end{equation}
and the one-sided accelerations are obtained by replacing $f_a,f_a'$ in Eq.~\eqref{eq:gc_acceleration_jump} by $F_\pm,f_\pm'(a)$, respectively. The main construction of this paper uses identical RN--AdS parameters on the two sides; the asymmetric formula demonstrates that this equality is not needed for local transverse geodesic extension.

The asymmetric expressions above describe the local geodesic behavior independently of the detailed matter matching. Within the Einstein--Maxwell model considered here, the cosmological constant is common to both regions, $\Lambda_+=\Lambda_-=\Lambda$. Moreover, the source-free dyonic identification adopted in Sec.~\ref{sec:dyonic_orientation} requires $Q_+^2=Q_-^2$. More general electromagnetic configurations would require additional junction sources and the corresponding Maxwell matching conditions.

\subsection{Grazing the inner shell}
\label{sec:grazing}
For the symmetric inner junction, the equality in Eq.~\eqref{eq:gc_throat} admits an explicit local analysis. Write $a=a_0$, $f_a=f(a)$, and $f_a'=f'(a)$. The signed proper-distance relation gives $w(\ell)=a+\sqrt{f_a}|\ell|+O(\ell^2)$. Inserting this expansion into Eq.~\eqref{eq:gc_radial} for a geodesic tangent to the shell yields
\begin{align}
\dot\ell^2&=C|\ell|+O(\ell^2),\label{eq:grazing_first_integral}\\
C&=\sqrt{f_a}\left(-\frac{E^2 f_a'}{f_a^2}+\frac{2L^2}{a^3}\right). \label{eq:grazing_coefficient}
\end{align}
For a nonzero causal tangent, $E^2/f_a=\varepsilon+L^2/a^2>0$. Since $f_a'<0$, the coefficient $C$ is strictly positive. Integrating the first integral on an incident or departing side gives
\begin{equation}
|\ell(\lambda)|=\frac{C}{4}(\lambda-\lambda_*)^2 +O\bigl((\lambda-\lambda_*)^4\bigr), \label{eq:grazing_quadratic}
\end{equation}
where $\lambda_*$ is the affine parameter of contact. Thus the incident geodesic reaches the shell in finite affine parameter with $\dot\ell(\lambda_*)=0$.

The departing one-sided solution can be taken either on the incident side or on the opposite side. In both cases the $\ell$ component of the tangent is continuous, and the tangential components agree because the induced metric and the constants $E,L$ agree. Both continuations are piecewise smooth, with a continuous tangent, and satisfy the geodesic equation off the shell. Reflection and passage therefore coexist in this class for the same incident grazing curve. This nonuniqueness reflects the regularity of the glued metric. For a locally Lipschitz metric, the geodesic equation admits $C^1$ solutions in the sense of Filippov \cite{Steinbauer2014}, but these solutions need not be unique; the grazing contact gives an explicit example. This result is local and concerns causal geodesics. A unique continuation in a more restrictive class would require an additional prescription, for example one selected by a specified family of smooth layers.

\subsection{Continuation across the horizons}
The zeros $w_\pm$ of $f$ are coordinate horizons. To exhibit their regularity, introduce the ingoing Eddington--Finkelstein coordinate
\begin{equation}
v=t+\int^w\frac{du}{f(u)}, \label{eq:gc_ef_coordinate}
\end{equation}
which gives
\begin{equation}
ds^2=f(w)dv^2-2\,dv\,dw-w^2d\Omega^2. \label{eq:gc_ef_metric}
\end{equation}
This metric is nondegenerate and smooth at both simple roots, provided $w_\pm>0$. An outgoing chart covers the complementary horizon branches. Horizon-specific Kruskal charts also cover the bifurcation spheres. Thus a geodesic reaching either horizon at finite affine parameter can be continued across it in an appropriate regular chart; a zero of $f$ is not a curvature singularity. A global construction must specify the corresponding analytic RN--AdS extensions on both sides of the inner shell. In particular, the Cauchy horizon is not a boundary at which the geodesic equations cease to make sense in the exact background, but its extension is not fixed uniquely by initial data on an ordinary Cauchy surface. The result below concerns the prescribed \emph{eternal, exact} background and does not establish stability of the Cauchy horizon under perturbations.

\subsection{Horizon charts and causal structure}
\label{sec:penrose}
\begin{figure}[t]
\centering
\includegraphics[width=\columnwidth]{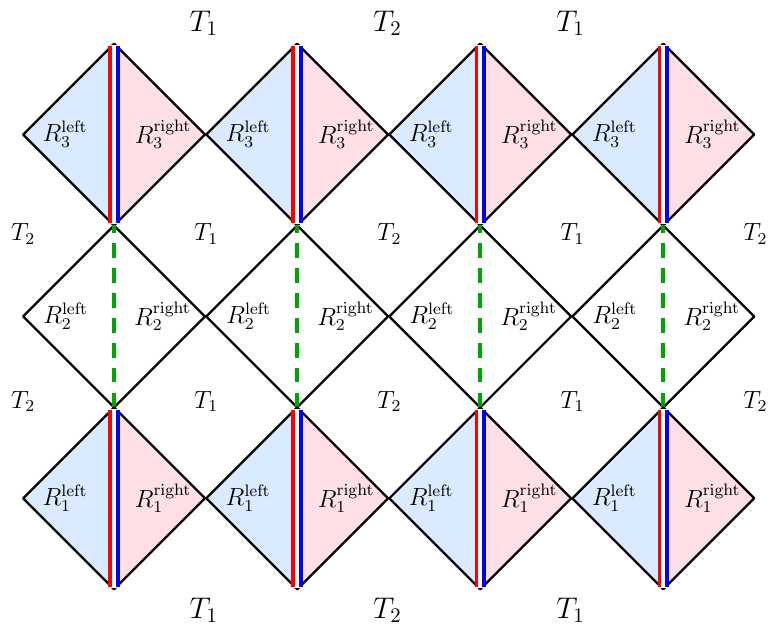}
\caption{Schematic Carter--Penrose diagram of the symmetric RN--AdS gluing. The static exterior sectors are labeled $R_1$ and $R_3$, and the static inner sectors adjoining the shell are labeled $R_2$. The labels $T_1$ and $T_2$ denote nonstatic sectors. Black diagonals indicate null horizons. The dashed green lines represent the timelike junction $w=a$, and the red and blue vertical lines represent timelike AdS boundaries. Each adjacent red--blue pair consists of the distinct boundaries of two neighboring copies, which are not identified. The superscripts distinguish the two sides of a shell or of such a pair, and the indices of $T_1$ and $T_2$ alternate between neighboring copies. The repeated blocks illustrate the causal arrangement.}
\label{fig:rnads_conformal_blocks}
\end{figure}

For each simple root $w_h\in\{w_-,w_+\}$, define $\gamma_h=f'(w_h)/2$. Its absolute value is the surface gravity for the adopted normalization of $t$. In particular, $\gamma_-<0<\gamma_+$. In the orbit space, let $w_*=\int dw/f(w)$ and $u=t-w_*$, $v=t+w_*$. Near $w_h$,
\begin{equation}
w_*=\frac{1}{2\gamma_h}\log\frac{|w-w_h|}{w_h}+b_h(w), \label{eq:horizon_tortoise}
\end{equation}
where $b_h$ is smooth at the root. Define
\begin{equation}
U_h=\eta_U e^{-\gamma_h u},\qquad V_h=\eta_V e^{\gamma_h v}, \label{eq:horizon_kruskal}
\end{equation}
where $\eta_U,\eta_V\in\{-1,+1\}$ are chosen by wedge so that $U_hV_h$ changes sign across the horizon. With this choice $U_hV_h$ is a nonzero smooth factor times $w-w_h$ near the root. The orbit-space metric is
\begin{equation}
ds_{(2)}^2=-\frac{f(w)}{\gamma_h^2 U_hV_h}\,dU_h\,dV_h . \label{eq:horizon_kruskal_metric}
\end{equation}
Its coefficient has a finite nonzero limit there. The intersection $U_h=V_h=0$ represents the bifurcation sphere in an extension that includes it. The signs of $\gamma_h$ regularize the inner and outer roots separately.

On each inner static copy the timelike shell is the curve $|U_-V_-|=\exp[2\gamma_-w_*(a)]$, with proper time $d\tau=\sqrt{f(a)}\,dt$. Across the two joined copies, use the signed tortoise coordinate $x=\operatorname{sgn}(\ell)\int_a^{w(\ell)}ds/f(s)$. The shell lies at $x=0$, and $x\to\pm\infty$ at the corresponding inner horizons. The orbit-space metric is $f(w)(dt^2-dx^2)$. With the same time origin and orientation on the two copies, the coordinates $\arctan(t-x)$ and $\arctan(t+x)$ put this double inner region in a conformal diamond. The shell is the timelike diagonal where the compact null coordinates coincide. In an outer static wedge, $w_*$ tends to a finite limit $w_{*\infty}$ because $f(w)\sim w^2/\ell_{\rm AdS}^2$. The boundary $v-u=2w_{*\infty}$ is therefore timelike in the conformal geometry.

Figure~\ref{fig:rnads_conformal_blocks} shows the repeated arrangement of static and nonstatic sectors. The shell joins the two $R_2$ sectors, where $a\leq w<w_-$. The $T_i$ sectors lie between the two horizons, and the exterior sectors $R_1$ and $R_3$ have $w>w_+$. The null edges separating $R_2$ from the nonstatic sectors represent branches of the inner horizon, while those adjoining the exterior sectors represent branches of the outer horizon. The figure gives a schematic conformal arrangement. A global extension requires a specification of the horizon-branch identifications.

In a contracting sector, both future radial expansions are negative. A future-directed radial null geodesic entering from an exterior crosses the outer and inner horizons and reaches the shell with $\dot w=-|E|$. Its continuation on the other side has $\dot w=|E|$. If the extension attaches an expanding sector across that side's future inner horizon, the ray can continue toward an exterior across the outer horizon. Each finite radial interval takes affine time $|\Delta w|/|E|$. The AdS boundary, if reached in the conformal diagram, lies at infinite affine parameter, as shown below.

\subsection{Affine distance to infinity}
For $w\geq a>0$, the RN--AdS curvature invariants are finite at every finite $w$, including $w_\pm$. Away from the shell and horizons the coefficients of the geodesic equations are smooth. Equation~\eqref{eq:gc_radial_w} also controls possible escape to $w\to\infty$. Since
\begin{equation}
f(w)=\frac{w^2}{\ell_{\rm AdS}^2}+1+O(w^{-1}), \label{eq:gc_ads_asymptotic}
\end{equation}
for timelike geodesics ($\varepsilon=1$) the radial right-hand side is eventually negative, so no timelike geodesic with finite $E,L$ can reach infinity. For null geodesics ($\varepsilon=0$), the radial equation takes the asymptotic form
\begin{equation}
\dot w^2=E^2-\frac{L^2}{\ell_{\rm AdS}^2}-\frac{L^2}{w^2}+O(w^{-3}). \label{eq:gc_null_asymptotic}
\end{equation}
A null ray reaching arbitrarily large $w$ has $E^2>L^2/\ell_{\rm AdS}^2$ and finite asymptotic radial velocity. Equality with $L\ne0$ is excluded by the negative $w^{-2}$ correction. Thus escape takes infinite affine parameter. For spacelike geodesics ($\varepsilon=-1$),
\begin{equation}
\dot w^2=\frac{w^2}{\ell_{\rm AdS}^2}+O(1), \qquad |\lambda|\sim\ell_{\rm AdS}\log w, \label{eq:gc_spacelike_asymptotic}
\end{equation}
on an escaping branch, again excluding arrival at infinity in finite affine parameter. The timelike conformal boundary of AdS therefore does not constitute a finite-affine-parameter endpoint of these bulk geodesics, even though null rays may reach it in finite static coordinate time.

\subsection{Conditions for geodesic completeness}
\label{sec:completeness}
For the prescribed gluing, geodesic completeness follows if the metric is continuous and nondegenerate, every finite-radius endpoint lies on an included regular horizon or matched shell, and no infinite sequence of crossings accumulates at finite affine parameter. Shell-tangent trajectories must be assigned an admissible continuation in the chosen piecewise-smooth class. The excision removes $w=0$, regular charts and the junction extend the corresponding finite-affine trajectories, and the AdS end is at infinite affine distance. The stated assumptions concern the global identifications as well as local continuation. The causal grazing calculation supplies examples of admissible continuations near the inner shell.

\subsection{Application to the areal-radius profiles}
For the first family in Sec.~\ref{sec:sigma_models}, the branches with $0<\lambda_1\leq2$ admit the symmetric inner gluing if the areal radius $a_0=\lambda_1 a_{\mathrm p}$ satisfies $0<a_0<w_-$ and the junction carries the required surface stress. The Simpson--Visser areal-radius profile is recovered at $\lambda_1=1$, with $a_0=a_{\mathrm p}$. Here the radial metric is fixed by $B=\Sigma'^2/f(\Sigma)$. The smooth Simpson--Visser metric uses a different radial coefficient. When $\lambda_1>2$, the additional extrema at $r=\pm a_{\mathrm p}\sqrt{\lambda_1-2}$ require independent branch identifications.

For the multiple-extremum profile, each root $\Sigma_m'(r_i)=0$ is an endpoint of a monotonic chart. A static timelike junction at $w_i=\Sigma_m(r_i)$ requires $f(w_i)>0$. The inner construction further requires $w_i<w_-$. The orientations of the retained sides distinguish minima from maxima and enter the Israel stresses. Applying the completeness criterion to a connected multiple-shell solution requires specifying and checking each interface, each horizon continuation, and the remaining boundaries.

\section{Photon Spheres and Critical Curves}
\label{sec:shadows}

For the inner--inner construction, the region $w>w_+$ is an unmodified RN--(A)dS exterior; the shell lies behind the Cauchy horizon and does not alter the photon-sphere critical curve seen by a static exterior observer. The discussion below of an exterior--exterior shell refers to a separate, illustrative configuration; the radial-stability analysis of Sec.~\ref{sec:fluid_stability} concerns inner throats and does not apply to it.

We investigate null geodesics in the smooth Einstein--Maxwell bulk regions of the constructed spacetime. Since the bulk electromagnetic Lagrangian is linear, photons follow null geodesics of the spacetime metric, without the effective optical metric characteristic of generic nonlinear electrodynamics. The effective surface fluid does not modify the smooth-bulk Maxwell propagation law; the global optical behavior may still depend on shell transmission and the prescribed matching. For a nonvanishing cosmological constant, the shadow must be defined relative to an observer at an admissible location, rather than by assuming asymptotic flatness. For the finite-distance angle we use the general construction reviewed in Ref.~\cite{PerlickTsupko2022}; see Ref.~\cite{Junior2026DeformedShadows} for an application to a charged geometry with a nonminimal matter coupling.

On any monotonic, nondegenerate branch, the areal radius $w=\Sigma(r)$ transforms the metric into
\begin{equation}
\begin{aligned}
ds^2={}&f(w)dt^2-\frac{dw^2}{f(w)}-w^2d\Omega^2,\\
f(w)={}&1-\frac{2M}{w}+\frac{Q^2}{w^2} -\frac{\Lambda w^2}{3},
\end{aligned}
\label{eq:shadow_lapse}
\end{equation}
where $Q^2=q_e^2+q_m^2$. For an equatorial null geodesic, the conserved energy and angular momentum are $E=f(w)\dot t$ and $L=w^2\dot\phi$. Defining $b=L/E$, the radial equation becomes
\begin{equation}
\dot w^2=E^2-\frac{L^2f(w)}{w^2}. \label{eq:shadow_radial_w}
\end{equation}
Consequently, the radial turning points satisfy
\begin{equation}
\begin{aligned}
0={}&\left(1+\frac{\Lambda b^2}{3}\right)w^4 -b^2w^2\\
&+2Mb^2w-Q^2b^2.
\end{aligned}
\label{eq:shadow_turning_quartic}
\end{equation}
This quartic explicitly retains the cosmological constant. The circular photon-orbit condition is instead
\begin{equation}
\left.\frac{d}{dw}\left(\frac{f(w)}{w^2}\right) \right|_{w=w_{\rm ph}}=0, \label{eq:photon_general_derivative}
\end{equation}
which yields
\begin{equation}
w_{\rm ph}^2-3Mw_{\rm ph}+2Q^2=0. \label{eq:Sigma_ph_equation}
\end{equation}
For the outer candidate photon sphere,
\begin{equation}
w_{\rm ph}=\frac{3M+\sqrt{9M^2-8Q^2}}{2}, \label{eq:Sigma_ph_outer}
\end{equation}
subject to reality, $f(w_{\rm ph})>0$, instability, and accessibility from the observer's region. The absence of $\Lambda$ from the photon-sphere equation results from an exact cancellation; it does not imply that the observable shadow is independent of $\Lambda$. Indeed, the critical impact parameter is
\begin{equation}
b_{\rm ph}^2=\frac{w_{\rm ph}^2}{f(w_{\rm ph})}. \label{eq:b_shadow_sigma_final}
\end{equation}

For a static observer at fixed areal radius $w_O$, with $f(w_O)>0$, the critical angular radius associated with an accessible unstable photon sphere satisfies
\begin{equation}
\sin^2\alpha_{\rm sh} =\frac{w_{\rm ph}^2 f(w_O)} {w_O^2 f(w_{\rm ph})}. \label{eq:shadow_local_angle}
\end{equation}
Here $\alpha_{\rm sh}$ is the angular radius measured from the radial direction on the local sky. The corresponding projected shadow radius is
\begin{equation}
R_{\rm sh}(w_O)\equiv w_O\sin\alpha_{\rm sh} =w_{\rm ph}\sqrt{\frac{f(w_O)}{f(w_{\rm ph})}}. \label{eq:shadow_observer_angle}
\end{equation}
Here the observer is taken to lie in the same admissible static region as the accessible photon sphere, and the appropriate angular branch is selected. In the de Sitter case the static region may be bounded by a cosmological horizon, whereas in anti-de Sitter space the limit $w_O\to\infty$ cannot be interpreted as the asymptotically flat shadow prescription.

For a separate static symmetric junction between two outer regions, at areal radius $a>w_+$, consider a static observer at $w_O>a$. More generally, the following expression requires $f(w)>0$ throughout the interval $a\leq w\leq w_O$. The access threshold for a null ray incident from the observer is then determined by
\begin{equation}
b_{\rm access}^2=\min_{a\leq w\leq w_O}\frac{w^2}{f(w)}. \label{eq:shell_access_threshold}
\end{equation}
If the outer unstable photon sphere belongs to the observer's exterior interval ($a\leq w_{\rm ph}\leq w_O$), the minimum is attained at $w_{\rm ph}$ and $b_{\rm access}=b_{\rm ph}$. If $a<w_O<w_{\rm ph}$ and there is no intervening optical extremum, the minimum occurs at $w_O$ and there is no intervening photon-sphere critical curve. If $a>w_{\rm ph}$ and there is no other intervening optical extremum, the minimum instead occurs at the shell, yielding $b_{\rm access}=a/\sqrt{f(a)}$ and the projected angular threshold $R_{\rm access}=a\sqrt{f(w_O)/f(a)}$. In either case, this is an \emph{access or transmission threshold}, not necessarily the boundary of a dark observed shadow: rays transmitted to the second exterior may be illuminated there. Equations~\eqref{eq:shadow_local_angle} and \eqref{eq:shadow_observer_angle} give the photon-sphere critical angle and projected radius when the accessible unstable photon sphere sets the threshold. A globally observed image requires a source distribution and ray tracing through the matched spacetime. In a nondegenerate $r$ chart, Eq.~\eqref{eq:shadow_radial_w} reads $\Sigma'^2\dot r^2+L^2 f(\Sigma)/\Sigma^2=E^2$. A zero of $\Sigma'$ at the edge of that chart does not define a bulk photon orbit.
\par
A central consequence of Eq.~\eqref{eq:shadow_observer_angle} is that \emph{the accessible photon-sphere critical curve is independent of the explicit functional form of $\Sigma(r)$}. All areal-radius profiles considered in Sec.~\ref{sec:sigma_models} produce the same lapse $f(w)$ on their nondegenerate RN--(A)dS branches. Hence, at fixed $M$, $Q$, $\Lambda$, and observer areal radius $w_O$, they share the same accessible outer photon-sphere radius, critical impact parameter, and projected photon-sphere critical radius, when the photon sphere is included in the exterior. The profiles can assign different values of the radial coordinate $r$ to the same areal photon sphere, but such coordinate differences do not change the observable. This equality is a direct consequence of the local isometry and should not be interpreted as a nontrivial degeneracy between inequivalent exterior metrics. Lima Junior, Crispino, Cunha, and Herdeiro showed that distinct black hole geometries can produce identical shadows when the relevant photon-sphere impact parameters, including the observer-redshift factors, agree \cite{LimaJunior2021SameShadow}. Their discussion also stresses that identical shadows need not imply identical gravitational lensing or global spacetime structure. In the present case, the agreement follows more directly from the local RN--(A)dS isometry of the bulk branches.

\begin{figure}[t]
 \centering
 \includegraphics[width=\columnwidth]{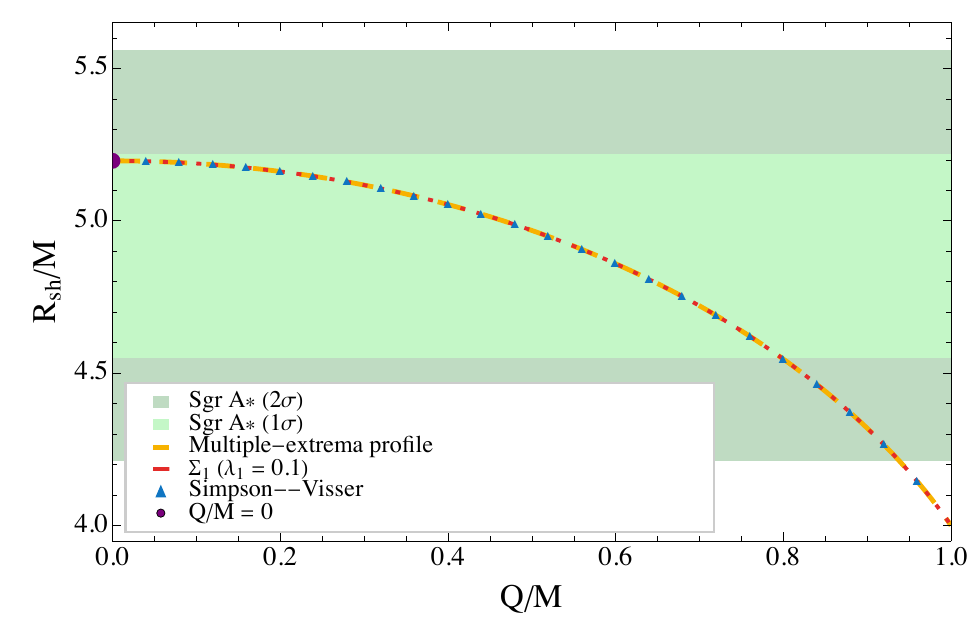}

\caption{RN photon-sphere critical radius $R_{\rm sh}/M$ versus $Q/M$, in the comparison limit $\Lambda=0$ and $w_O\to\infty$. All three monotonic areal-radius parametrizations give the same single curve by local isometry. The shaded green regions represent the $1\sigma$ and $2\sigma$ shadow-radius intervals inferred for Sgr~A$^*$ from calibration of the Event Horizon Telescope (EHT) image and a combination of stellar-orbit mass-to-distance estimates \cite{EHT2022VI,Vagnozzi:2022moj}. The three plot styles trace the same RN relation. These observational bands are included only as reference benchmarks and do not constitute constraints on the internal RN--AdS junction or predictions of a global ray-traced image.}
 \label{fig:sh}
\end{figure}

Figure~\ref{fig:sh} represents the single RN photon-sphere critical curve $R_{\rm sh}/M$ as a function of $Q/M$ in the asymptotically flat comparison $\Lambda=0$, $w_O\to\infty$. Every monotonic areal-radius parametrization yields that same curve identically. For $\Lambda<0$ the observer must instead be specified at finite areal radius. The comparison assumes the same physical parameters, the same observer areal radius, and an exterior containing the same accessible photon sphere in each model; it does not apply to an exterior truncated at $a>w_{\rm ph}$. It does \emph{not} establish equality of globally ray-traced images if the junctions connect different regions or admit additional photon trajectories. A global shadow analysis would require the complete shell geometry and explicit propagation across every relevant interface.

\section{Conclusions}
\label{sec:conclusion}
The radial null focusing equation gives a coordinate-independent criterion for a bounce in spherical Einstein--Maxwell theory. Ordinary Maxwell stress saturates the radial null energy condition, so the areal radius is affine-linear along every smooth radial null segment. A minimum of the coordinate profile $\Sigma(r)$ alone therefore cannot produce a smooth reversal of a crossing congruence. On the nonconstant branches the local solution is dyonic RN--(A)dS. The one- and multiple-extremum profiles illustrate how the same bulk metric can be represented on different coordinate intervals, with physical throats determined by the junction data. The analysis establishes a single-shell solution. For several interfaces, the results give local matching and stability criteria, with a connected configuration requiring a separate specification of the intermediate patches and their identifications.

The symmetric construction excises the central singular region and joins two RN--AdS copies at a timelike shell of radius $a_0$ below the inner horizon. In a common oriented frame, the electric and magnetic fields match continuously and carry flux through a neutral shell. The Israel layer violates the NEC in every null direction. Its radial null integral per unit Killing energy is $-4/(\kappa^2a_0)$, which gives the positive jump in radial null expansion. Linear electrodynamics thus supplies the flux through the throat but none of the defocusing, which is carried entirely by the surface stress of the shell. This normalized integral remains finite and negative as the shell approaches the inner horizon, even though the proper energy of the layer tends to zero. The geometry is smooth in the retained bulk and has distributional curvature at the shell. For a linear barotropic response, subextremal examples admit a restoring spherical mode at linear order. Increasing $\beta_t^2=(dP_t/d\sigma)_0$ weakens the restoring term in the inner static region. The stable interval shrinks with leading width $Ma_0/(4Q^2)$ as $a_0\to0$ at fixed $M$ and $Q\ne0$. Separate tests at several candidate radii do not determine the spectrum of a connected multiple-shell system.

Transverse geodesics pass through the shell with continuous tangent. At a causal grazing encounter, the normal distance is quadratic in the affine parameter near contact, and both reflection and passage give local piecewise-smooth continuations with the same tangent. The horizon charts describe radial continuation through the inner and outer horizons. The conformal diagram locates the shell in the repeated block arrangement. Completeness of a global extension still depends on its full horizon identifications and on the treatment of tangent trajectories. All these statements refer to the exact, eternal background. Infalling trajectories reach the shell only after crossing the Cauchy horizon, where perturbations are blueshifted and the local energy of linear waves can diverge \cite{PoissonIsrael1990,Kehle2021}. The dynamical fate of this region is the main physical limitation of the construction. For static observers in the retained exterior, the photon-sphere critical curve is fixed by the RN--AdS parameters. An interior junction of the type studied here thus changes the continuation of infalling trajectories while leaving that exterior critical curve invariant.

Three extensions follow from these results. The first is to complete the global block identifications and to test the two local grazing continuations against families of smooth layers with the same limiting Israel stress. Comparing families would determine whether the limiting trajectory depends on the regularization. A smooth layer would need additional matter with negative radial null-energy contribution to produce the requisite integrated defocusing.

The second is to test dynamical stability beyond spherical shell motion. Gauge-invariant Einstein--Maxwell perturbations on the retained patches can be combined with linearized gravitational and electromagnetic junction conditions for a perturbed surface \cite{KodamaIshibashi2004,PaniEtAl2009}. This requires a constitutive law for nonspherical surface perturbations and specified conditions at the AdS boundary. Evolution toward the inner horizon must also track the fluxes that can drive mass inflation. This would test whether the static throat remains accessible in perturbed solutions.

The third is to complete explicit connected realizations with an arbitrary chosen finite number of shells, specifying all intermediate regions and flux orientations. The coupled junction equations would determine whether a stable isolated shell remains stable after other interfaces are introduced. Together, these extensions test whether the local separation between source-free electromagnetic flux and matter-supported defocusing persists in a globally specified dynamical spacetime.

\begin{acknowledgments}
FSNL acknowledges funding from the Funda\c{c}\~ao para a Ci\^encia e a Tecnologia (FCT) through the research grant UID/04434/2025 (DOI 10.54499/UID/04434/2025). This study was financed in part by the Coordenação de Aperfeiçoamento de Pessoal de Nível Superior - Brasil (CAPES) - Finance Code 001. MER thanks Conselho Nacional de Desenvolvimento Científico e Tecnológico (CNPq), Brazil, for partial financial support.

\end{acknowledgments}

\end{document}